\documentclass[aip,pof,amsmath,amssymb,reprint,floatfix,longbibliography]{revtex4-1}
\usepackage[utf8]{inputenc}
\usepackage[T1]{fontenc}
\usepackage{mathptmx}
\usepackage{graphicx}
\usepackage{dcolumn}
\usepackage{bm}
\usepackage[hidelinks]{hyperref}
\newcommand{\Kstar}{0.271}
\newcommand{\Gstar}{0.525}
\newcommand{\Wstar}{1.613}
\newcommand{\Kcut}{1.27}
\newcommand{\Csr}{1.322}
\newcommand{\Csi}{3.772}
\newcommand{\Clr}{0.637}
\newcommand{\Cli}{3.346}
\newcommand{\Lstar}{23.2}
\newcommand{\Vstar}{5.96}
\newcommand{\nall}{66}
\newcommand{\nup}{54}
\newcommand{\Emean}{-0.14}
\newcommand{\Estd}{0.13}
\newcommand{\Rmean}{1.21}
\newcommand{\Rstd}{0.23}
\newcommand{\Nlow}{9}
\newcommand{\Nhigh}{28}
\newcommand{\Emfive}{-0.24}
\newcommand{\nstable}{12}
\newcommand{\nwrong}{9}
\newcommand{\Ewrong}{0.16}
\newcommand{\ngas}{36}
\newcommand{\Nglow}{10}
\newcommand{\Nghigh}{22}
\newcommand{\Egmean}{-0.14}
\newcommand{\Egstd}{0.13}
\newcommand{\Klong}{0.18}
\newcommand{\Tts}{7.2--12.0}
\newcommand{\Tbs}{$47^\circ$--$70^\circ$}
\newcommand{\Ans}{11--12}
\newcommand{\Ttc}{8.1--12.3}
\newcommand{\Tbc}{$58^\circ$--$70^\circ$}
\newcommand{\Anc}{14--15}
\newcommand{\Fslope}{0.37}
\newcommand{\Fcut}{1.7}
\newcommand{\Fstd}{0.04}
\newcommand{\Fn}{15}
\newcommand{\Flow}{13.5}
\newcommand{\Fhigh}{23.1}
\newcommand{\KappaSLo}{0.72}
\newcommand{\KappaSHi}{0.79}
\newcommand{\KappaCLo}{0.53}
\newcommand{\KappaCHi}{0.61}
\newcommand{\Ushear}{5.6}
\newcommand{\Ulength}{0.009}
\newcommand{\Urate}{2.9}
\newcommand{\Uwave}{56}
\newcommand{\Udepths}{4.5 to 12}
\newcommand{\Udepthc}{10 to 22}
\newcommand{\PinchC}{11}
\newcommand{\PinchWave}{270}
\newcommand{\PinchR}{2.5}
\newcommand{\PinchGroup}{2.6}
\newcommand{\WaveLo}{0.06}
\newcommand{\WaveHi}{0.21}
\newcommand{\DaLo}{0.3}
\newcommand{\DaHi}{0.9}
\newcommand{\DaFrozenLo}{7.7}
\newcommand{\DaFrozenHi}{8.6}
\newcommand{\LimKthirty}{1.5}
\newcommand{\LimKten}{2.2}
\newcommand{\NetLo}{0.13}
\newcommand{\NetHi}{0.38}
\newcommand{\HLz}{0.0012}
\newcommand{\HLpart}{1}
\newcommand{\HeldK}{13}
\newcommand{\Heldlo}{0.17}
\newcommand{\Heldhi}{0.31}
\newcommand{\Freemax}{1.6}
\newcommand{\CavAbs}{0.6}
\newcommand{\CavAbsLow}{3}
\newcommand{\CavRelLo}{0.4}
\newcommand{\CavRelHi}{19}
\newcommand{\ArmHeld}{0.18}
\newcommand{\ArmRatio}{26}
\newcommand{\Aone}{57}
\newcommand{\Cnose}{17.5}
\newcommand{\Cflank}{16.3}
\newcommand{\Nlaws}{0.4 to 0.5}
\newcommand{\Nlawc}{0.1}
\newcommand{\Vks}{12--13}
\newcommand{\Vkc}{15--16}
\newcommand{\Frlow}{5.7}
\newcommand{\Fron}{12.5}
\newcommand{\Dcrit}{7.1}
\newcommand{\Vslope}{0.71}
\newcommand{\Vs}{0.8--1.0}
\newcommand{\Vc}{0.7--0.9}
\newcommand{\Vw}{2.2}
\newcommand{\Vrten}{0.47}
\newcommand{\Vrone}{0.35}
\newcommand{\VlineRs}{0.26}
\newcommand{\Vaten}{0.45}
\newcommand{\Srten}{2}
\newcommand{\Stand}{0.78--0.82}
\newcommand{\ConfLo}{1.7}
\newcommand{\ConfHi}{3.4}
\newcommand{\ConfGap}{0.09}
\newcommand{\NKin}{1.4}
\newcommand{\EvenRatio}{1.76}
\newcommand{\tabArms}{3\% & 5.6 & 1.26 & 0.174 & 0.129 & 0.32 & & 2 & 5 & 5 \\
5\% & 11.5 & 2.25 & 1.49 & 1.32 & 1.36 & & 4 & 9 & 8 \\
10\% & 34.3 & 4.65 & 4.61 & 4.63 & 4.71 & & 14 & 21 & 17 \\}
\newcommand{\ArmFrontHi}{13}
\newcommand{\ArmFrontLo}{35}
\newcommand{\ArmPubHi}{10}
\newcommand{\ArmPubLo}{46}
\newcommand{\SoundLo}{0.03}
\newcommand{\SoundHi}{0.04}
\newcommand{\SoundKlo}{1.4}
\newcommand{\SoundKhi}{1.8}
\newcommand{\LimMachTen}{0.90}
\newcommand{\LimMachFifty}{0.68}
\newcommand{\LossModelLo}{1.3}
\newcommand{\LossModelHi}{2.2}
\newcommand{\StarLo}{0.47}
\newcommand{\StarHi}{0.54}
\newcommand{\GainNose}{15.1, 17.5 and 25.8}
\newcommand{\GainFlank}{14.3, 16.3 and 23.1}
\newcommand{\GainFactor}{40, 80 and 1000}
\newcommand{\SadN}{17}
\newcommand{\SadNone}{ten}
\newcommand{\SadSome}{seven}
\newcommand{\SadMachMin}{0.99}
\newcommand{\SadGap}{20}
\newcommand{\SadPinch}{0.34}
\newcommand{\ShapeBody}{7.2}
\newcommand{\StretchSLo}{5}
\newcommand{\StretchSHi}{9}
\newcommand{\StretchCLo}{13}
\newcommand{\StretchCHi}{20}
\newcommand{\QfrontSLo}{0.90}
\newcommand{\QfrontSHi}{0.95}
\newcommand{\QfrontCLo}{0.79}
\newcommand{\QfrontCHi}{0.86}
\newcommand{\ModelWaveLo}{0.73}
\newcommand{\ModelWaveHi}{0.89}
\newcommand{\ThinLongLo}{3}
\newcommand{\ThinLongHi}{7}
\newcommand{\PubMillerTop}{18.8}
\newcommand{\PubSimS}{10.9}
\newcommand{\PubSimD}{23}
\newcommand{\PubFlat}{7.9 and 10.7}
\newcommand{\FloorRate}{0.3}
\newcommand{\StarTop}{0.57}
\newcommand{\StarTopAt}{50}
\newcommand{\StarTen}{0.44}
\newcommand{\StarFour}{0.26}
\newcommand{\TurnedErr}{4\times10^{-5}}
\newcommand{\ObK}{56}
\newcommand{\ObZero}{1.56}
\newcommand{\ObFortyFive}{0.54}
\newcommand{\ObAngleS}{56}
\newcommand{\ObAngleC}{59}
\newcommand{\ShapeThird}{2.9}
\newcommand{\Sgrid}{2\times10^{-4}}
\newcommand{\NoseOverLo}{5}
\newcommand{\NoseOverHi}{11}
\newcommand{\NoseOverGas}{20}
\newcommand{\SoundOnlyTen}{0.43}
\newcommand{\SoundOnlyWave}{34}
\newcommand{\OrdPush}{6.3}
\newcommand{\BrTwoRate}{0.33}
\newcommand{\KstarMinAt}{200}
\newcommand{\KstarMinDrop}{3}
\newcommand{\DropS}{11}
\newcommand{\AlongS}{11.5}
\newcommand{\LossAxLo}{1.3}
\newcommand{\LossAxHi}{1.6}
\newcommand{\LossPlLo}{1.8}
\newcommand{\LossPlHi}{2.2}
\newcommand{\LowSeen}{10 and 11}
\newcommand{\LowNoneC}{13}
\newcommand{\SphR}{10.0--10.2}
\newcommand{\CylR}{11.9--14.0}
\newcommand{\Sph}{10}
\newcommand{\Cyl}{12 to 14}
\newcommand{\RuleS}{0.2}
\newcommand{\OnAbs}{0.1}
\newcommand{\OnRel}{0.5}
\newcommand{\OnRelCyl}{0.02}
\newcommand{\MachTwentyLo}{0.1}
\newcommand{\MachTwentyHi}{0.8}
\newcommand{\MachFiveLo}{0.4}
\newcommand{\MachFiveHi}{0.9}
\newcommand{\MachFiveLast}{46}
\newcommand{\LongCutLo}{6}
\newcommand{\LongCutHi}{11}
\newcommand{\AnsNose}{11.4 to 12.4}
\newcommand{\AgreeFlow}{0.15}
\newcommand{\AgreeS}{0.05}
\newcommand{\OnsetPerS}{3.9}
\newcommand{\OnsetKS}{24}
\newcommand{\AgreeC}{0.09}
\newcommand{\OnsetPerC}{5.2}
\newcommand{\OnsetKC}{24}
\newcommand{\ThreeS}{10.1}
\newcommand{\ThreeC}{13.7, 13.7 and 13.8}
\newcommand{\FloorTop}{0.8}
\newcommand{\MapGases}{fifteen}
\newcommand{\OnsetFrontS}{0.29}
\newcommand{\OnsetDeepS}{2.8}
\newcommand{\OnsetFrontC}{0.32}
\newcommand{\OnsetDeepC}{1.5}
\newcommand{\TgapHi}{1.7}
\newcommand{\AnsFine}{10.9 to 11.8}
\newcommand{\MidS}{10.1}
\newcommand{\AncFine}{13.7 to 14.8}
\newcommand{\MidC}{13.7}
\newcommand{\VupMax}{0.14}
\newcommand{\VupFlow}{0.11}
\newcommand{\VruleLow}{0.7}
\newcommand{\VruleHigh}{0.2}
\newcommand{\VlowRs}{2 to 3}
\newcommand{\VlowRe}{350}
\newcommand{\VlowS}{2.4}
\newcommand{\VlowC}{0.8}
\newcommand{\VregHi}{5\times10^{-4}}
\newcommand{\VregRate}{0.08}
\newcommand{\VregRateLow}{0.06}
\newcommand{\VregGap}{0.003}
\newcommand{\VregChi}{10.5}
\newcommand{\tabConv}{$\chi_{37}$ & 12.1 & 14.3 & 16.3 & 23.1 \\
$kR$ & 30 & 40 & 56 & 200 \\
$\sigma_{\mathrm{r}}/a_{\mathrm{w}}$ & 1.3 & 3.1 & 5.1 & 10.6 \\ \colrule
27 nodes & 0.4949 & 1.0430 & 1.5574 & 2.5490 \\
35 nodes & 0.4965 & 1.0416 & 1.5569 & 2.5435 \\
57 nodes & 0.4932 & 1.0420 & 1.5566 & 2.5396 \\
111 nodes & 0.4942 & 1.0420 & 1.5566 & 2.5395 \\}
\newcommand{\ConvChi}{10.5}
\newcommand{\ConvK}{25}
\newcommand{\ConvGrow}{0.003}
\newcommand{\ConvShort}{0.01}
\newcommand{\ConvRatio}{0.2}
\newcommand{\ConvDrift}{0.04}
\newcommand{\ConvNodes}{151}
\newcommand{\StrainLo}{0.24}
\newcommand{\StrainHi}{0.41}
\newcommand{\DampChi}{9.7}
\newcommand{\DampScatter}{0.29}
\newcommand{\ClearS}{14}
\newcommand{\ClearC}{20}
\newcommand{\SatFreq}{36}
\newcommand{\PubMillerPerfect}{15.1}
\newcommand{\PubMillerOff}{8 to 36}
\newcommand{\SeedFlank}{21}
\newcommand{\SeedRead}{0.13}
\newcommand{\SeedNeed}{3}
\newcommand{\ConfGapLow}{0.32}
\newcommand{\ConfN}{six}
\newcommand{\ConfFreqLo}{8}
\newcommand{\SeedRadius}{3.18}
\newcommand{\StrainNegS}{52}
\newcommand{\GasLoS}{1.06}
\newcommand{\GasHiS}{1.26}
\newcommand{\StrainNegC}{46}
\newcommand{\GasLoC}{1.05}
\newcommand{\GasHiC}{1.18}
\newcommand{\dd}{\mathrm{d}}
\newcommand{\ii}{\mathrm{i}}
\newcommand{\ee}{\mathrm{e}}
\newcommand{\Rs}{\mathrm{Re}_S}
\newcommand{\Rb}{\mathrm{Re}_2}

\begin{document}

\title{Shear-driven instability of shock fronts at high density ratio}

\author{William B\'ethune}
\affiliation{DPHY, ONERA, Universit\'e Paris-Saclay, F-91120 Palaiseau, France}
\date{\today}

\begin{abstract}
A planar shock in a perfect gas is stable. Yet bow shocks ripple when the gas is strongly compressed, and so do the spiral arms of model galaxies; no known local theory predicts the onset, growth rate or wavelength of these ripples. I show that the shear left behind a shock front can destabilize it. I treat its linear stability for short ripples, analytically in the limit of strong compression and numerically otherwise. A deformed front sheds vorticity, and the shear keeps this vorticity in phase with the ripple. A closed-form dispersion relation follows: a shock of high density ratio is unstable whenever the gas behind it is sheared, whatever the origin of the shear, and its fastest ripple grows at about half the shear rate. A curved shock creates this shear itself, but its curvature also takes back part of the growth: ripples grow only beyond a critical density ratio, 10 to 12 on a sphere and 12 to 15 on a cylinder at Mach 10. Where tested, the instability is convective: the front amplifies upstream disturbances. Viscous damping hardly matters at high Reynolds numbers. Free-flight experiments on spheres report ripples above this threshold, but none measured their wavelength or growth. For model spiral arms, sheared by rotation, the theory recovers published growth rates within 10\% for strong arms only. Linear and local, it gives wavelengths, growth rates and thresholds that can help tell physical ripples from numerical ones and guide future experiments.
\end{abstract}

\maketitle

\section{\label{sec:intro}Introduction}

\begin{figure*}
\includegraphics[width=\textwidth]{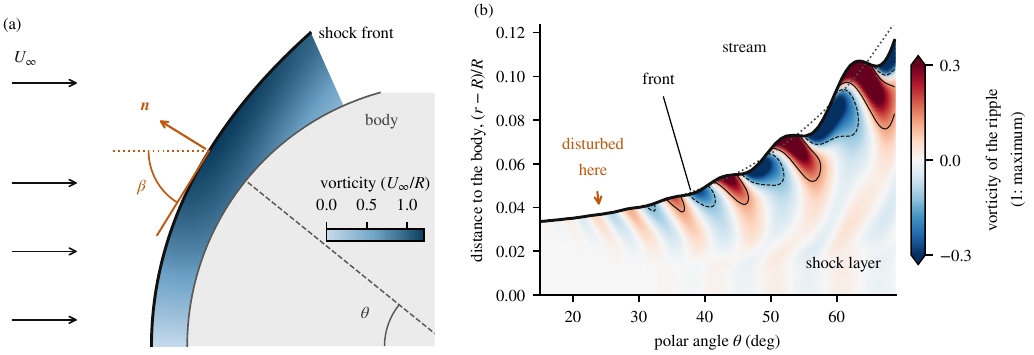}
\caption{\label{fig:setup}Bow shock ahead of a sphere of radius $R$ in a uniform stream of velocity $U_\infty$ (perfect gas, Mach 10); $\theta$ is the polar angle from the nose. (a) Steady flow at an adiabatic index $\gamma=1.4$, for which the shock layer, i.e., the compressed gas between the front and the body, is deep enough to be seen. Shades: vorticity generated by the curved front. The shock angle $\beta$ is measured between the stream and the front, whose normal is $\bm n$. (b) Linear ripple growing along the front at $\gamma=1.06$ (density ratio of 23 at $\theta=37^\circ$), with the shock layer unrolled along the body: response of the whole flow (Sec.~\ref{sec:gain}) to a small disturbance of the upstream density, applied near the arrow, at the frequency $18\,U_\infty/R$. Thick line: front, with a magnified displacement; dotted line: its steady position. Colors: vorticity of the ripple, normalized by its maximum and saturated at $\pm0.3$; contours at $\pm0.12$ (solid: positive, dashed: negative).}
\end{figure*}

Shocks form ahead of blunt bodies in supersonic flight, around stars that move through interstellar gas, at the head of astrophysical jets, where gas falls onto stars and disks, and along the spiral arms of galaxies. The shape of the shock front controls the heat loads on a vehicle\cite{Kirk2009} and the places where interstellar clouds gather.\cite{WadaKoda2004} Both depend on whether the front stays smooth. Figure~\ref{fig:setup} illustrates the subject of this paper: a small disturbance of the stream is amplified as it travels along a curved shock.

\paragraph*{What is known.} A planar shock between two uniform states is linearly stable in a perfect gas;\cite{Erpenbeck1962,Majda1983} instability, or the spontaneous emission of sound, requires an unusual equation of state.\cite{Dyakov1954,Kontorovich1958,SwanFowles1975,BatesMontgomery2000,Griffiths1976} A stable shock still transmits disturbances as vorticity, entropy and sound.\cite{McKenzieWestphal1968} \emph{Curved} shocks behave differently. Deformed bow shocks have been reported in ballistic experiments with heavy gases since the late 1970s, as recalled in Refs.~\onlinecite{Baryshnikov2008,Baryshnikov2016}. \citet{HornungLemieux2001} fired spheres into propane and carbon dioxide: the bow shock was smooth at density ratios of 12 and 13 across it, and visibly deformed at 17 and 20. They attributed the instability to the layer of vorticity that a curved shock leaves behind.\cite{Truesdell1952,Hayes1957} Deformed bow shocks were also observed ahead of bodies with sharp edges, for which an acoustic feedback was invoked,\cite{Ohnishi2015,Kikuchi2017} and in simulations at low adiabatic index.\cite{Svetsov2001} Two other instabilities of curved shocks should be distinguished from the present subject. That of the thin, cold shells of decelerating or radiative shocks relies on the inertia of the shell\cite{Vishniac1983,Dgani1996} or on the shear within a shell bounded by two shocks;\cite{BlondinKoerwer1998} that of the entropy layer of blunted plates does not involve the front.\cite{DietzHein1999}

In the simulations of a blunted wedge by Kirk,\cite{Kirk2009} the instability of the shock layer raises the mean heat flux to its aft part by up to 20\%. \citet{Ohnishi2015} noted that no linear analysis of this instability was available. Later, \citet{Anton2025} simulated the bow shock of a Martian entry capsule and analyzed the linear response of a sphere-cone with a fitted shock:\cite{Anton2026a} upstream disturbances are amplified by transmission across the front, convective growth in the sheared layer behind it, and corrugation of the front, which reinforces this growth. The energy gain follows a scaling law with two fitted constants. No axisymmetric perturbation grows at a fixed position.\cite{Anton2026b} A fitted law gives neither the wavelength nor the threshold, and need not carry over to other flows. Simulations also face a specific difficulty: shock-capturing schemes can produce ripples of their own,\cite{Quirk1994,Sidharth2026} so that an independent prediction is needed to tell physical ripples from numerical ones.

\paragraph*{A parallel problem.} In two-dimensional models of disk galaxies, the shocks that form along the spiral arms develop a ``wiggle instability'' that breaks the arms into clumps.\cite{WadaKoda2004} It was first attributed to a Kelvin--Helmholtz instability of the gas behind the shock,\cite{WadaKoda2004} then to the vorticity generated by a deformed front and accumulated over repeated passages through the arms,\cite{Kim2014} and to the periodicity of the flow itself.\cite{Sormani2017} Simulations of a patch of the disk point to the Kelvin--Helmholtz instability, combined with repeated passages.\cite{Mandowara2022} The linear analyses\cite{Kim2014,Sormani2017} rely on the periodicity of the flow or on a numerical solution for a given galaxy. To my knowledge, the aerodynamic and astrophysical studies do not cite each other.

\paragraph*{What is missing.} Numerical analyses of one body have thus shown that the corrugation of the front couples with the sheared layer, and that the gain increases with the density ratio;\cite{Anton2026a,Anton2026b} a threshold of about 10 was proposed from an order-of-magnitude argument;\cite{Ohnishi2015} and a deformed front is known to shed vorticity in spiral arms.\cite{Kim2014} However, no linear theory gives the growth rate and wavelength of ripples as functions of the shear and density ratio at the shock, and applies to both bow shocks and spiral arms. This paper proposes one, and locates the threshold numerically for two bodies. It then examines whether ripples grow in place or as they travel along the front, how viscosity damps them, how the predictions compare with published experiments and simulations, and what they imply for dissociating gases and model spiral arms. It is restricted to a well-defined problem: the linear stability of a curved shock to ripples that are short compared with the distance over which the flow varies along the front and with the distance to the axis. The depth of the shock layer, which is not large compared with the ripples, is retained in the calculations. My approach is to look for the smallest set of ingredients that makes a shock front unstable, to solve the corresponding problem analytically, and only then to restore the complexity of each flow. I first consider an \emph{inviscid} gas, then add viscosity. I do not consider the nonlinear evolution of the ripples, the receptivity of the flow, a global instability of the whole flow, straight flanks, or the boundary layer on the body.

\section{\label{sec:framework}Shear behind a shock}

The instability depends on two properties of a shock: its density ratio and the shear that it leaves behind. I consider a gas of density $\rho$, velocity $\bm V$ and pressure $P$, inviscid until Sec.~\ref{sec:viscous}. It obeys the Euler equations, and a shock is a discontinuity across which mass, momentum and energy are conserved (Appendix~\ref{app:viscous}). I denote by $u_1$ and $u_2$ the normal velocities upstream (1) and downstream (2) of the steady front, by $v_{\mathrm{t}}$ the velocity along it, the same on both sides, and by
\begin{equation}
\chi\equiv\frac{\rho_2}{\rho_1}=\frac{u_1}{u_2}
\label{eq:chi}
\end{equation}
the density ratio of the shock. For a perfect gas of adiabatic index $\gamma$, $\chi$ is at most $(\gamma+1)/(\gamma-1)$, i.e., 6 for $\gamma=1.4$ and 21 for $\gamma=1.10$. Dissociation and radiative cooling lower the effective value of $\gamma$, and thus allow larger density ratios.

The central quantity is the shear just behind the front,
\begin{equation}
S\equiv-\left.\frac{\partial V}{\partial y}\right|_{y=0},
\label{eq:shear}
\end{equation}
where $y$ is the distance downstream of the front and $V$ the velocity of the gas along the front at this distance, equal to $v_{\mathrm{t}}$ at $y=0$. The shear is not a free parameter: it is set by the shape of the front or by the upstream flow.

\paragraph{Curved front in a uniform stream.} Let $U_\infty$ be the velocity of the stream and $\beta$ the shock angle, i.e., the angle between the stream and the front, so that $u_1=U_\infty\sin\beta$ and $v_{\mathrm{t}}=U_\infty\cos\beta$ [Fig.~\ref{fig:setup}(a)]. A front has two principal curvatures: $\kappa$ in the plane that contains the stream and the normal to the front, and the transverse curvature $\kappa_\perp$ in the perpendicular direction. The shock ahead of a cylinder placed across the stream has $\kappa_\perp=0$, whereas the axisymmetric shock ahead of a sphere has $\kappa_\perp\approx\kappa$ (exactly on the axis). Only $\kappa$ makes $v_{\mathrm{t}}$ vary along the path of the gas on the front. Gas parcels that crossed the front at different places therefore move at different velocities: the gas is sheared. The corresponding vorticity $W_2$ [shades in Fig.~\ref{fig:setup}(a)] is\cite{Truesdell1952,Hayes1957,Hornung1998}
\begin{equation}
W_2=\kappa v_{\mathrm{t}}\,\frac{(\chi-1)^2}{\chi}.
\label{eq:vorticity}
\end{equation}
In coordinates attached to the front, with $x$ the distance along it, $W_2=S+\kappa v_{\mathrm{t}}+\partial_xu_2$. Where $\chi$ is constant along the front, as behind a strong shock in a perfect gas, the last term is $-\kappa v_{\mathrm{t}}/\chi$, and
\begin{equation}
S=\kappa v_{\mathrm{t}}\,\frac{(\chi-1)(\chi-2)}{\chi}.
\label{eq:shear_curved}
\end{equation}

\paragraph{Straight front in a rotating flow.} In a frame that rotates at the rate $\Omega$, the momentum equation along a straight steady front implies that the flux $uW$ is continuous across it, where $u$ is the normal velocity and $W$ the absolute vorticity, i.e., that measured in a nonrotating frame. With $W_1$ the absolute vorticity upstream, $W_2=\chi W_1$ and
\begin{equation}
S=\chi W_1-2\Omega.
\label{eq:shear_disk}
\end{equation}

In both cases, $S\propto\chi$ and $u_2\propto1/\chi$ when $\chi\gg1$. At a higher density ratio, the gas leaves the front more slowly and is more strongly sheared. The distance $u_2/S$ that the gas travels in one shearing time $1/S$ therefore decreases as $1/\chi^2$. This distance is the natural length scale of the problem.

\section{\label{sec:reduced}A sheared shock front}

\begin{figure*}
\includegraphics[width=\textwidth]{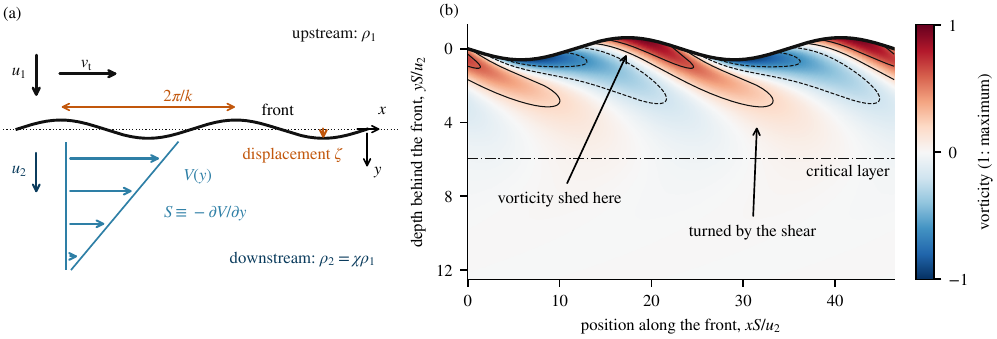}
\caption{\label{fig:mode}Sheared shock front. (a) Notation: normal velocities $u_1$ and $u_2$ on the two sides of the front, velocity $v_{\mathrm{t}}$ along it. The front is displaced by $\zeta$; behind it, the velocity $V$ along the front decreases with the distance $y$ at the rate $S$. (b) Fastest-growing ripple for a density ratio $\chi\rightarrow\infty$. Colors: vorticity perturbation, normalized by its maximum; contours at $\pm0.2$ and $\pm0.6$ (solid: positive, dashed: negative). Thick line: front, of arbitrary amplitude. Dash-dotted line: critical layer, where the gas moves at the phase velocity of the ripple.}
\end{figure*}

I now consider the simplest sheared shock, the \emph{sheared front}: a planar front followed by a uniform shear [Fig.~\ref{fig:mode}(a)]. I derive the growth rate of its ripples in the limit of high density ratio. The main result is the dispersion relation, Eq.~\eqref{eq:disp}.

\subsection{\label{sec:ordering}Scales and equations of a short ripple}

Consider a ripple whose wavelength is short compared with the distance over which the steady flow varies \emph{along} the front. I use the coordinates of Fig.~\ref{fig:mode}(a), in the frame moving at the velocity $v_{\mathrm{t}}$ along the front, and write every perturbation as a normal mode, $X'(y)\exp(\sigma t+\ii kx)$, with wavenumber $k$ and $\sigma=\sigma_{\mathrm{r}}+\ii\sigma_{\mathrm{i}}$: $\sigma_{\mathrm{r}}$ is the growth rate, $\sigma_{\mathrm{i}}$ the frequency, and $-\sigma_{\mathrm{i}}/k$ the phase velocity. In the frame of the body, the frequency of the ripple is $\omega=kv_{\mathrm{t}}-\sigma_{\mathrm{i}}$. Near the front, the steady flow in the moving frame is $V\simeq-Sy$ along the front and $u\simeq u_2$ across it.

The depth of a ripple, i.e., the distance over which it extends behind the front, can be estimated as follows. The ripple feeds on the vorticity that it sheds at the front, and that moves away at the velocity $u_2$. Old vorticity, now at a depth $y$, hardly acts on the front, for two reasons. It was shed when the ripple was weaker, by a factor $\exp(-\sigma_{\mathrm{r}}y/u_2)$, and the velocity that it induces at the front is attenuated by $\exp(-ky)$. The ripple thus extends over a depth of about $u_2/(\sigma_{\mathrm{r}}+ku_2)$. Since the shear is the source of the instability, the fastest-growing ripple, hereafter the fastest ripple, must have $\sigma_{\mathrm{r}}\sim S$ and $k\sim S/u_2$, the only rate and wavenumber that can be formed from $S$ and $u_2$. Its depth is then of the order of $u_2/S$, as confirmed by the solution derived below [Fig.~\ref{fig:mode}(b)].

This depth must be compared with that of the shock layer, i.e., the layer of compressed gas between the front and the body. For a curved shock, the depth of the shock layer is of the order of $1/(\kappa\chi)$ by conservation of mass, whereas $u_2/S\sim1/(\kappa\chi^2)$. The ripple therefore occupies a fraction $\sim1/\chi$ of the shock layer. This separation of scales orders the terms of the linearized equations and the models of this paper (Table~\ref{tab:order}). It is only asymptotic: at $\chi=16$ and the polar angle $\theta=37^\circ$, the shock layer of a sphere is $\ShapeBody\,u_2/S$ deep (Sec.~\ref{sec:whole}), about half the wavelength of the fastest ripple at this density ratio. At such density ratios, the theory must be tested against the quasi-parallel modes and the response of the whole flow (Sec.~\ref{sec:curved}). At leading order, neither the wall, nor the curvature, nor the gradients of density and pressure matter. The curvature acts only through the value of $S$.

\begin{table}
\caption{\label{tab:order}Models used in this paper, from the simplest to the most complete.}
\begin{ruledtabular}
\begin{tabular}{lll}
Model & Flow behind the front & Section\\ \colrule
Limit $\chi\rightarrow\infty$ & uniform shear, & \ref{sec:limit}\\
 & incompressible gas & \\[2pt]
Sheared front & uniform shear, any density ratio & \ref{sec:finite}\\[2pt]
Thin-layer model & thin curved layer on a wall & \ref{sec:loss}\\[2pt]
Quasi-parallel modes & computed shock layer, & \ref{sec:whole}\\
 & at one position & \\[2pt]
Response of the & computed flow, from & \ref{sec:threshold}, \ref{sec:gain}\\
whole flow & the nose to the flank & \\
\end{tabular}
\end{ruledtabular}
\end{table}

For the first two models of Table~\ref{tab:order}, the perturbations of velocity $(v',u')$ along $(x,y)$ and of pressure $P'$ satisfy
\begin{align}
D\,P'+\rho_2c_2^2\left(\partial_yu'+\ii kv'\right)&=0,\label{eq:red1}\\
D\,u'+2\Omega v'+\tfrac{1}{\rho_2}\partial_yP'&=0,\label{eq:red2}\\
D\,v'-(S+2\Omega)u'+\tfrac{\ii k}{\rho_2}P'&=0,\label{eq:red3}
\end{align}
where $D\equiv\sigma-\ii kSy+u_2\partial_y$ is the rate of change following the gas, and $\rho_2$ and $c_2$ are the density and the sound speed behind the front.

The conditions at the front follow from the Rankine--Hugoniot conditions, Eq.~\eqref{eq:rankine}. A front displaced by $\zeta\exp(\sigma t+\ii kx)$ moves at $\sigma\zeta$ and is inclined by $\ii k\zeta$. For a strong shock (negligible upstream pressure) in a perfect gas, $\chi$ is constant and, at $y=0$,
\begin{align}
u'&=\left(1-\tfrac1\chi\right)\sigma\zeta,\label{eq:bcu}\\
P'&=-2\rho_2u_2\left(1-\tfrac1\chi\right)\sigma\zeta,\label{eq:bcp}\\
v'&=(u_1-u_2)\,\ii k\zeta+(S-S_1)\zeta.\label{eq:bcv}
\end{align}
Here $S_1$ is the shear of the upstream flow: $S_1=0$ for a uniform stream and $S_1=W_1-2\Omega$ for a disk. For an isothermal shock, as in the cooled gas of Sec.~\ref{sec:arms}, Eqs.~\eqref{eq:bcu} and \eqref{eq:bcp} are replaced by $u'=(1+1/\chi)\sigma\zeta$ and $P'=-2\rho_2u_2\sigma\zeta$. Finally, no sound wave may enter from $y\rightarrow\infty$. Equations~\eqref{eq:red1}--\eqref{eq:bcv} are derived step by step in Appendix~\ref{app:viscous}. I refer to them as the \emph{sheared-front problem}.

Equation~\eqref{eq:bcv} is the engine of the instability: an inclined front deflects the gas along itself. This deflection velocity $v'$ is proportional to $u_1=\chi u_2$, and dominates the other perturbations at high density ratio.

\subsection{\label{sec:limit}Limit of high density ratio}

I now let the density ratio $\chi\rightarrow\infty$, for wavelengths comparable to $u_2/S$. The gas is strongly compressed when it crosses the front, but it then moves slowly compared with the sound speed: for a strong shock in a perfect gas, the Mach number behind the front is $u_2/c_2=(\chi+1)^{-1/2}$. If the ripple also moves slowly relative to this gas, compared with the sound speed, the perturbations behave as in an incompressible fluid; this second condition is the more demanding one (Sec.~\ref{sec:finite}). According to Eqs.~\eqref{eq:bcu}--\eqref{eq:bcv}, $u'$ and $P'$ at the front also become negligible relative to $v'$. Only the following problem remains:
\begin{gather}
\partial_yu'+\ii kv'=0,\label{eq:lim1}\\
D\,u'+\tfrac{1}{\rho_2}\partial_yP'=0,\qquad D\,v'-Su'+\tfrac{\ii k}{\rho_2}P'=0,\label{eq:lim2}
\end{gather}
with, at the front $y=0$,
\begin{equation}
u'=0,\qquad P'=0,\qquad v'=\ii ku_1\zeta\equiv v'_0,\label{eq:lim3}
\end{equation}
where the subscript 0 denotes values at the front.

The Coriolis force has disappeared, because in an incompressible flow it is balanced by an additional pressure, which vanishes at the front with $u'$. At this order, \emph{rotation acts only through the value of the shear} [Eq.~\eqref{eq:shear_disk}]. This is why, in this limit, bow shocks and spiral shocks obey the same equations.

\subsection{\label{sec:dispersion}Dispersion relation}

This problem can be solved exactly. I give only the main steps here; Appendix~\ref{app:viscous} contains the complete derivation, including viscosity.

\paragraph{Vorticity.} Taking the curl of Eq.~\eqref{eq:lim2} eliminates the pressure and gives $D\,W'=0$ for the vorticity perturbation $W'\equiv\ii ku'-\partial_yv'$. The vorticity produced at the front forms a wake behind it (the wake of the front, not of the body), which is simply carried by the sheared flow:
\begin{equation}
W'(y)=W'_0\,\exp\left(-\frac{\sigma y}{u_2}+\frac{\ii kSy^2}{2u_2}\right).
\label{eq:Z}
\end{equation}
At $y=0$, the momentum equation along the front gives $W'_0=\sigma v'_0/u_2$: the front sheds vorticity at a rate proportional to $\sigma$.

\paragraph{Induced velocity.} Mass conservation, Eq.~\eqref{eq:lim1}, relates the velocity to the vorticity,
\begin{equation}
\partial_y^2u'-k^2u'=\ii k\,W',
\label{eq:u}
\end{equation}
with $u'=0$ and $\partial_yu'=-\ii kv'_0$ at the front, and $u'\rightarrow0$ as $y\rightarrow\infty$. There are three conditions for a second-order equation: the additional one selects $\sigma$. Multiplying Eq.~\eqref{eq:u} by $\exp(-ky)$ and integrating over the wake gives this condition, $\int_0^\infty W'\ee^{-ky}\,\dd y=v'_0$. With Eq.~\eqref{eq:Z} and the time $\tau=y/u_2$ elapsed since the gas crossed the front, it reads
\begin{equation}
\sigma\int_0^\infty\exp\left[-(\sigma+ku_2)\,\tau+\tfrac{\ii}{2}\,kSu_2\,\tau^2\right]\dd\tau=1.
\label{eq:disp}
\end{equation}
This is the dispersion relation of a sheared front at high density ratio. Only two properties of the flow enter: the shear $S$ and the normal velocity $u_2$ behind the front. This relation rests on three assumptions: the shear is uniform over the depth of the ripple, no wall lies within this depth, and the perturbations are incompressible. Equation~\eqref{eq:disp} is written for $k>0$ and $S>0$. The integral can be expressed with the complementary error function: Eq.~\eqref{eq:disp} is equivalent to
\begin{equation}
\sigma\,\sqrt{\frac{\pi}{2kSu_2}}\;\ee^{\ii\pi/4}\,\ee^{z^2}\operatorname{erfc}(z)=1,\quad z\equiv\ee^{\ii\pi/4}\frac{\sigma+ku_2}{\sqrt{2kSu_2}}.
\label{eq:erfc}
\end{equation}
For $\sigma_{\mathrm{r}}<0$, the vorticity of Eq.~\eqref{eq:Z} grows with depth: the damped solutions are not modes bounded at infinity, and are defined by the analytic continuation, Eq.~\eqref{eq:erfc}.

\subsection{\label{sec:mechanism}Mechanism}

The terms of Eq.~\eqref{eq:disp} have a simple interpretation.
\begin{enumerate}
\item \emph{The front sheds vorticity.} An inclined front deflects the gas along itself. The ripple travels relative to the gas and grows, so that successive parcels are deflected differently. These differences amount to vorticity, produced at a rate proportional to $\sigma$ (prefactor of the integral).
\item \emph{The wake acts back on the front.} The vorticity shed in the past induces a velocity normal to the front. This velocity is small for old vorticity, which was shed when the ripple was weaker and has since moved away from the front (real part of the exponent). The vorticity is also shifted along the front, because the ripple has traveled in the meantime (imaginary part of $\sigma$).
\item \emph{The shear turns the wake.} The deeper gas lags behind the gas at the front. This lag also shifts the vorticity along the front, by a phase that increases as $\tau^2$ (factor $\ee^{\ii kSu_2\tau^2/2}$). The ripple travels in the same direction as the deeper gas, so that the shear compensates part of the previous shift. This tilting of vorticity by a shear is that of Kelvin's sheared waves,\cite{Kelvin1887} also known as the Orr mechanism.\cite{Orr1907}
\end{enumerate}
At this order, the conditions of Eq.~\eqref{eq:lim3} allow no normal velocity $u'$ just behind the front. The velocity induced by the whole wake must therefore balance the one caused by the deflection of the gas. The left-hand side of Eq.~\eqref{eq:disp} is the ratio of these two velocities; it must equal one. Figure~\ref{fig:mode}(b) shows the resulting pattern. The bands of vorticity are inclined because the ripple travels. The shear turns them with depth, until they are perpendicular to the front at the critical layer. Most of the vorticity lies between the front and this layer.

\paragraph{Role of the shear.} Without shear, the ratio in Eq.~\eqref{eq:disp} is $\sigma/(\sigma+ku_2)$. It cannot equal one for $k\neq0$, and no ripple can grow. The ripple leaves its old vorticity behind, out of phase with the new one, so that their effects partly cancel. The shear carries the old vorticity in the direction of the ripple. This reduces the phase difference, and allows the ratio to reach one.

\paragraph{Role of the front.} The front is the only source of vorticity in this problem: the shear would have nothing to act upon if the front were held in place. A Kelvin--Helmholtz instability would instead require an inflection point in the velocity profile, and no front. On a bow shock, the ripples disappear when the front is held in place (Sec.~\ref{sec:whole}).

\paragraph{Relation to other mechanisms.} Many shear instabilities can be understood as two waves that travel along separate interfaces, and that amplify each other when they are locked in phase.\cite{BainesMitsudera1994} The present instability is similar, but there is a single interface: the second partner is the vorticity that the front itself sheds. A coupling between the corrugation of a bow shock and the sheared layer behind it was described in the linear analysis of Ref.~\onlinecite{Anton2026a}; it is isolated here in its simplest form. The mechanism also differs from the vortical-acoustic cycle of shocked accretion flows,\cite{Foglizzo2002} in which the vorticity shed by the front acts back on it through sound waves. Sound plays no role in Eq.~\eqref{eq:disp}.

\subsection{\label{sec:growth}Growth rate and wavelength}

\begin{figure*}
\includegraphics[width=\textwidth]{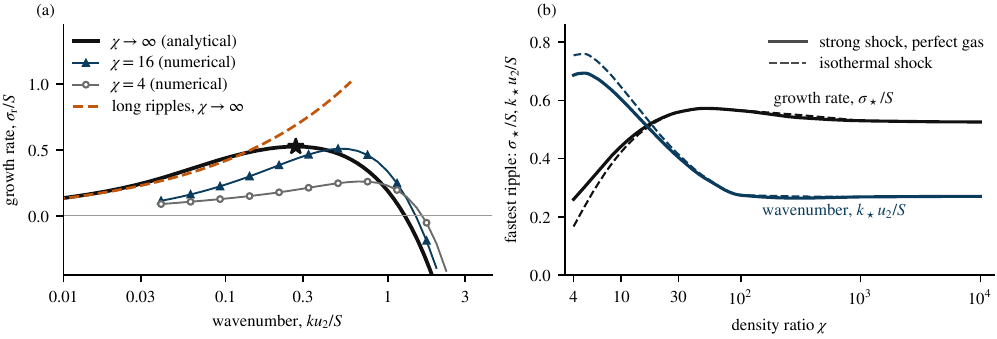}
\caption{\label{fig:dispersion}Ripples of a sheared front; rates are in units of the shear $S$ and wavenumbers in units of $S/u_2$, with $u_2$ the normal velocity behind the front. (a) Growth rate against the wavenumber $k$. Thick solid line: analytical solution for a density ratio $\chi\rightarrow\infty$, Eq.~\eqref{eq:disp}; star: fastest ripple; dashed line: its limit for long ripples, Eq.~\eqref{eq:long}. Lines with symbols: numerical solutions of the sheared-front problem, Eqs.~\eqref{eq:red1}--\eqref{eq:bcv}, at $\chi=16$ and 4 (strong shock in a perfect gas), without expansion in $1/\chi$. (b) Growth rate $\sigma_\star$ and wavenumber $k_\star$ of the fastest ripple against $\chi$, from the same numerical solutions, for a strong shock in a perfect gas (solid lines) and for an isothermal shock (dashed lines).}
\end{figure*}

The solid line of Fig.~\ref{fig:dispersion}(a) shows the most unstable solution of Eq.~\eqref{eq:disp}. Its fastest ripple, denoted by a star, has the growth rate $\sigma_\star$ and the wavenumber $k_\star$:
\begin{equation}
\sigma_\star=\Gstar\,S\quad\text{at}\quad k_\star=\Kstar\,\frac{S}{u_2}.
\label{eq:max}
\end{equation}
Its wavelength is $2\pi/k_\star=\Lstar\,u_2/S$. The frequency $\sigma_{\mathrm{i}}$ increases with the wavenumber. The fastest ripple has $\sigma_{\mathrm{i}}=\Wstar\,S$: it moves at the speed $\sigma_{\mathrm{i}}/k=\Vstar\,u_2$ relative to the gas at the front, in the direction in which the deeper gas is moving. Ripples with $k>\Kcut\,S/u_2$ are damped; for $k\gg S/u_2$, their damping rate tends to $ku_2$, the rate at which the wake leaves the vicinity of the front. Equation~\eqref{eq:disp} has a sequence of other unstable solutions, which grow more slowly and reach deeper (at most $\BrTwoRate\,S$ for the second one). Only the first solution, the most unstable in this limit, is followed below; the modes computed across whole shock layers (Sec.~\ref{sec:curved}) involve no such choice.

For long ripples, $k\ll S/u_2$, the attenuation $\exp(-ky)$ is negligible, and dimensional analysis requires $\sigma=C\sqrt{ku_2S}$. The constant $C$ is the most unstable solution of $C\int_0^\infty\exp(-C\tau+\ii\tau^2/2)\,\dd\tau=1$, i.e.,
\begin{equation}
\sigma\simeq(\Csr+\Csi\,\ii)\sqrt{k\,u_2S}.
\label{eq:long}
\end{equation}
This limit gives the growth rate to within 10\% for $k<\Klong\,S/u_2$ [dashed line in Fig.~\ref{fig:dispersion}(a)]. Since the product $u_2S$ tends to $\kappa u_1v_{\mathrm{t}}$ (curved shock) or $u_1W_1$ (disk) as $\chi\rightarrow\infty$, the growth rate of long ripples does not depend on the density ratio in this limit; at finite $\chi$, long ripples grow more slowly [Fig.~\ref{fig:dispersion}(a)].

With Eqs.~\eqref{eq:shear_curved} and \eqref{eq:shear_disk} for $\chi\gg1$, the largest growth rate is $\sigma_\star\simeq\Gstar\,\chi\kappa v_{\mathrm{t}}$ for a curved shock and $\Gstar\,(\chi W_1-2\Omega)$ for a disk. For a curved shock, the corresponding wavelength is $\Lstar\,u_1/(\kappa v_{\mathrm{t}}\chi^2)$: ripples grow faster and become shorter as the density ratio increases.

\paragraph{Oblique ripples.} So far, the wavevector was along the shear. Let it now make an angle $\varphi$ with the direction $x$ of the shear, in the plane of the front, and let $k$ be its magnitude. Without rotation, the perturbations $P'$ and $u'$ and the velocity perturbation along the wavevector satisfy Eqs.~\eqref{eq:red1}--\eqref{eq:bcv} with $S$ and $S_1$ replaced by $S\cos\varphi$ and $S_1\cos\varphi$: only the component of the shear along the wavevector tilts the wake (Appendix~\ref{app:viscous}). The velocity perturbation across the wavevector is forced by $u'$ and does not act back. This is the analog of the transformation of \citet{Squire1933} for parallel shear flows. If $\sigma=S\,G(ku_2/S)$ is the rate of a ripple with $\varphi=0$, an oblique ripple has
\begin{equation}
\sigma=S\cos\varphi\;G\!\left(\frac{ku_2}{S\cos\varphi}\right),
\label{eq:oblique}
\end{equation}
at any density ratio; in Eq.~\eqref{eq:disp}, $kS$ becomes $kS\cos\varphi$. The largest growth rate is reduced by the factor $\cos\varphi$, at a wavelength longer by the factor $1/\cos\varphi$: the fastest ripples have their crests across the shear.

\subsection{\label{sec:finite}Finite density ratio}

Equation~\eqref{eq:disp} holds for $\chi\rightarrow\infty$. At finite $\chi$, I solve the sheared-front problem, Eqs.~\eqref{eq:red1}--\eqref{eq:bcv}, numerically (Appendix~\ref{app:viscous}), following each ripple by continuation from this limit. The symbols of Fig.~\ref{fig:dispersion}(a) show the growth rates for $\chi=16$ and 4. The sheared front is unstable in both cases: even at $\chi=4$, the fastest ripple grows at $\StarFour\,S$.

Figure~\ref{fig:dispersion}(b) shows $\sigma_\star$ and $k_\star$ against $\chi$. When $\chi$ decreases from the limit, $\sigma_\star$ first increases, reaches $\StarTop\,S$ near $\chi=\StarTopAt$, and then decreases, to $\StarTen\,S$ at $\chi=10$; it is within 10\% of its limit for $\chi\gtrsim15$. The wavenumber $k_\star$ passes through a minimum near $\chi=\KstarMinAt$, \KstarMinDrop\% below its limit; at lower $\chi$, the fastest ripple becomes shorter: its wavelength is \LimKthirty{} to \LimKten{} times shorter than in Eq.~\eqref{eq:max} for $\chi$ between 30 and 10. Beyond $\chi\approx8$, the strong shock in a perfect gas and the isothermal shock differ by less than 0.05 in Fig.~\ref{fig:dispersion}(b). This figure, rather than Eq.~\eqref{eq:max}, gives $\sigma_\star$ and $k_\star$ of a sheared front; a curved shock adds other terms of the same order $1/\chi$, which reduce the growth rate further (the loss of Sec.~\ref{sec:loss}).

Two effects of order $1/\chi$ make the limit slow to reach; the conditions at the moving front shorten the ripples most, and sound is not what drives the instability. The first is compressibility: relative to the gas at the front, the fastest ripple travels at \LimMachFifty{} to \LimMachTen{} times the sound speed for $\chi$ from 50 to 10 (the phase velocity of the limit would give $\Vstar/(\chi+1)^{1/2}$), so that the perturbations are not incompressible. The second is the normal velocity and the pressure that the moving front imposes behind it, i.e., the terms in $\sigma\zeta$ of Eqs.~\eqref{eq:bcu} and \eqref{eq:bcp}; relative to the velocity $v'$ along the front, this normal velocity is $|\sigma|/(ku_1)$, i.e., $\OrdPush/\chi$ for the fastest ripple of the limit.

Solving the sheared-front problem with each effect alone separates them. Without the terms in $\sigma\zeta$, i.e., with compressibility alone, $\sigma_\star$ decreases steadily when $\chi$ decreases, to $\SoundOnlyTen\,S$ at $\chi=10$, where $k_\star$ exceeds its limit by only \SoundOnlyWave\%. When instead the sound speed of the shocked gas is raised until $u_2/c_2=0.01$, all else being equal, the fastest ripple still grows, faster by \SoundLo{} to $\SoundHi\,S$ for $\chi$ from 50 to 10, and its wavelength, for $\chi\leq30$, is still \SoundKlo{} to \SoundKhi{} times shorter than in the limit. Both the maximum of $\sigma_\star$ near $\chi=\StarTopAt$ and most of the shortening thus come from the conditions at the front.

\section{\label{sec:curved}Curved shocks}

A bow shock differs from the sheared front of Sec.~\ref{sec:reduced} in three ways: its curvature lowers the growth rate, this loss leads to a threshold, and ripples grow only over a finite path. The limit $\chi\rightarrow\infty$ [Eq.~\eqref{eq:disp}] and the sheared-front problem at finite $\chi$ [Fig.~\ref{fig:dispersion}(b)] know the front at one point only. I use three further models (Table~\ref{tab:order}): a \emph{thin-layer model} of the shocked gas, with a wall at its base; the \emph{quasi-parallel modes} of the computed shock layer at one polar angle, which can be followed along the front; and the \emph{response of the whole flow} to a disturbance of the stream, which makes no assumption about the wavelength.

Results for bow shocks are given in units of the radius $R$ of the body and of the velocity $U_\infty$ of the stream. Positions along the shock are given by the polar angle $\theta$, measured from the nose [Fig.~\ref{fig:setup}(a)]. Unless otherwise stated, the gas is perfect and the Mach number of the stream is $M_\infty=10$; the adiabatic index $\gamma$, between 1.05 and 1.4, then sets the density ratio, which decreases away from the nose. I denote by $\chi_{\mathrm{n}}$ its value at the nose, where the shock is normal to the stream, and I label each flow by $\chi_{37}$, the value of $\chi$ at $\theta=37^\circ$, a representative position on the flank. For a sphere at $\gamma=1.10$, for instance, $\chi_{\mathrm{n}}=\Cnose$ and $\chi_{37}=\Cflank$, where the shock angle is $\beta=\Aone^\circ$.

\subsection{\label{sec:loss}Stabilization by curvature}

The curvature $\kappa$ of the front creates the shear, but it also introduces terms of order $1/\chi$. The growth rate increases as $\chi\kappa v_{\mathrm{t}}$. A correction of relative order $1/\chi$ therefore subtracts a rate that, at leading order, \emph{does not depend on the density ratio}. I call this rate the loss; it gathers what the sheared front omits: the curvature of the front, the gradients of the steady flow and the wall.

To compute the loss, I use the \emph{thin-layer model} (Appendix~\ref{app:thin}). Its steady flow is the layer behind a strong shock of constant curvature in a perfect gas, in which each parcel keeps its entropy and follows the front, as in the classical theory of thin shock layers.\cite{Freeman1956} Its ripples obey the linearized Euler equations across this layer, with all its gradients, its curvature, the jump conditions at the front and a wall at its base. The pressure of the stream is neglected, so that $\chi=(\gamma+1)/(\gamma-1)$ everywhere along the front. This model has no adjustable parameter and depends only on $\kappa$, $\beta$ and $\chi$ at the point considered, and on whether the flow is planar ($\kappa_\perp=0$) or axisymmetric ($\kappa_\perp=\kappa$). For $\chi$ from 12 to 20 and shock angles from $41^\circ$ to $70^\circ$, its loss relative to the sheared front of the same $\chi$, taken at the wavenumber of Eq.~\eqref{eq:max}, is \LossModelLo{} to $\LossModelHi\,\kappa U_\infty$ (at $\theta=37^\circ$, $\kappa R$ is \KappaSLo{} to \KappaSHi{} on spheres with $\chi_{37}$ from 12 to 23 and \KappaCLo{} to \KappaCHi{} on cylinders with $\chi_{37}$ from 15 to 24).

At $\beta=56^\circ$ and for $\chi$ from 12 to 20, this loss is \LossAxLo{} to $\LossAxHi\,\kappa U_\infty$ in an axisymmetric flow and \LossPlLo{} to $\LossPlHi\,\kappa U_\infty$ in a planar one: the transverse curvature lowers the loss. A nonzero Gaussian curvature of the front, $\kappa\kappa_\perp$, is not required: the shock ahead of a cylinder is unstable. Conversely, the straight conical shock ahead of a sharp cone has $\kappa=0$, produces no vorticity, and is stable to this mechanism.

\subsection{\label{sec:whole}Tests on computed bow shocks}

To test the thin-layer model, I compute the whole flow between a body and its bow shock, without assuming a thin layer or a strong shock (Appendix~\ref{app:equations}). The shock is fitted: its position is one of the unknowns, and the jump conditions are imposed exactly. There is thus no numerical diffusion of the shock and no risk of a grid-induced instability.\cite{Quirk1994} At a given polar angle $\theta$, I then look for modes $\exp(\sigma t+\ii kR\theta)$ of the shock layer: the wavenumber $k$ is measured along the body. Along the front, at the distance $d$ from the body, wavenumbers are smaller by the factor $1+d/R$, which exceeds unity by \StretchSLo{} to \StretchSHi\% on these spheres and \StretchCLo{} to \StretchCHi\% on these cylinders. These \emph{quasi-parallel modes} retain the gradients of the steady flow across the layer and along it, its curvature, the displacement of the front, and the wall. They neglect the change of the amplitude of the ripple along the front over one wavelength, and are invariant in the transverse direction, i.e., axisymmetric on a sphere.

\begin{figure*}
\includegraphics[width=\textwidth]{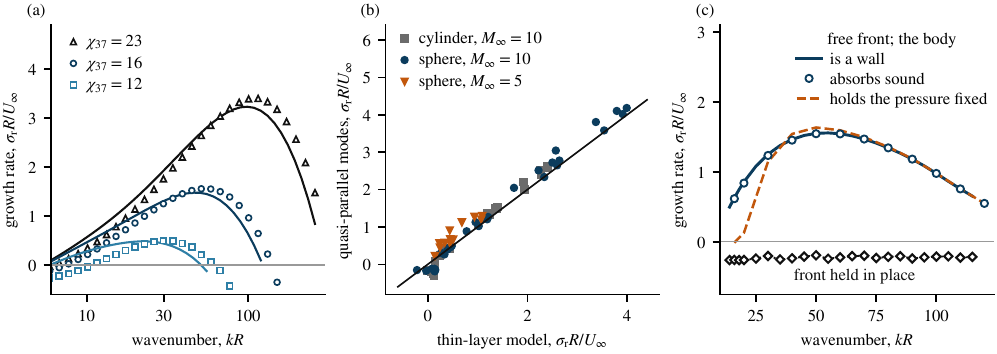}
\caption{\label{fig:rates}Quasi-parallel modes of computed bow-shock layers in perfect gases. (a) Growth rate against the wavenumber $k$ at $\theta=37^\circ$ on spheres (Mach 10), for three density ratios $\chi_{37}$ at this position: quasi-parallel modes (symbols) and thin-layer model of Sec.~\ref{sec:loss} (lines). (b) Largest growth rate at \nall{} positions along bow shocks, for two bodies and two Mach numbers $M_\infty$: quasi-parallel modes against the thin-layer model; line: equality. (c) Ripples need a front free to deform, and only long ones feel the body: largest growth rate of the quasi-parallel modes of a sphere ($\chi_{37}=16$, Mach 10) at $\theta=37^\circ$, against $k$. Front free to deform, ahead of a body that is a wall (solid line), absorbs sound (circles), or holds the pressure fixed (dashed line); front held in place (diamonds).}
\end{figure*}

On a sphere at $\chi_{37}=16$, the shear at $\theta=37^\circ$ is $S=\Ushear\,U_\infty/R$ and $u_2/S=\Ulength\,R$: the fastest ripple of the sheared front would have a wavenumber of $\Uwave/R$ along the front and grow at $\Urate\,U_\infty/R$. For $\chi_{37}$ from 12 to 23, the wavelength $2\pi/k_\star$ ranges from \WaveHi{} to $\WaveLo\,R$ on a sphere. The body lies \Udepths{} lengths $u_2/S$ behind the front of a sphere, and \Udepthc{} behind that of a cylinder.

Figure~\ref{fig:rates}(a) compares the thin-layer model with the quasi-parallel modes on spheres. The model roughly reproduces the short-wave cutoff for $\chi_{37}=12$ and 16, but not the damping of the longest ripples ($kR$ below \LongCutLo{} to \LongCutHi), and the wavenumber of its fastest ripple is \ModelWaveLo{} to \ModelWaveHi{} times that of the quasi-parallel modes. Figure~\ref{fig:rates}(b) gathers \nall{} positions along the bow shocks of spheres and cylinders, with $\chi$ between \Nlow{} and \Nhigh. At the \nup{} unstable positions, the growth rate of the model minus that of the quasi-parallel modes is \mbox{$(\Emean\pm\Estd)\,U_\infty/R$} (mean and standard deviation); without the loss, it would be $(\Rmean\pm\Rstd)\,U_\infty/R$. The bias is larger at Mach~5 ($\Emfive\,U_\infty/R$), where the shock is not as strong as the model assumes, and \nwrong{} of the \nstable{} stable positions are predicted to be marginally unstable, with growth rates below $\Ewrong\,U_\infty/R$. The thin-layer model thus accounts for the loss, but neither for the wavelength nor for the threshold (Sec.~\ref{sec:threshold}).

The ripples of the computed layers keep the wavelength of those of a sheared front, and grow more slowly. On a sphere at $\theta=37^\circ$, the largest growth rate of the quasi-parallel modes is \NetLo{} to $\NetHi\,S$ for $\chi_{37}$ from 12 to 23, compared with \StarLo{} to $\StarHi\,S$ for the sheared front [Fig.~\ref{fig:dispersion}(b)]. The wavenumber of the fastest mode, measured along the front, is \QfrontSLo{} to \QfrontSHi{} times that of the sheared front (\QfrontCLo{} to \QfrontCHi{} times on the cylinders). In the fastest mode at $\chi_{37}=16$, the velocity perturbation along the front, which carries the deflection of the gas by the inclined front, is largest at the front. It falls to a third of this value within \ShapeThird{} lengths $u_2/S$, and stays near or below this level down to the body, only \ShapeBody{} lengths behind the front.

\paragraph{Front held in place.} According to Sec.~\ref{sec:mechanism}, the instability requires a front free to deform. To hold the front of a sphere ($\chi_{37}=16$) in place, I replace the jump conditions with the requirement that no perturbation of vorticity, entropy or sound enters the layer from the front [diamonds in Fig.~\ref{fig:rates}(c)]. At polar angles of $23^\circ$, $37^\circ$ and $52^\circ$, every mode with $kR>\HeldK$ then decays, at a rate between \Heldlo{} and $\Heldhi\,U_\infty/R$, whereas the growth rate reaches $\Freemax\,U_\infty/R$ with a free front. This test removes both the vorticity shed by the front and its reflection of sound, and I could not separate the two on a bow shock. The separation is made only on the sheared front, which remains unstable when the gas behind it carries no sound (Sec.~\ref{sec:finite}); it is an inference that the same holds on a bow shock, where a wall lies a few lengths $u_2/S$ behind the front.

\paragraph{Role of the body.} The shock layer is also a cavity between the front and the body, in which sound could resonate. To test whether the ripples rely on such a resonance, I let the body absorb the sound that reaches it along its normal. For $\chi_{37}\geq16$, the largest growth rate changes by at most \CavAbs\% [Fig.~\ref{fig:rates}(c)], and by \CavAbsLow\% at $\chi_{37}=12$, close to the threshold. If the body instead holds the pressure fixed ($P'=0$), sound is reflected with the opposite sign; the largest growth rate then increases, by \CavRelLo{} to \CavRelHi\% in the five cases computed. The long ripples feel the body most [$kR\lesssim30$ in Fig.~\ref{fig:rates}(c)]. For shorter ripples, the instability is therefore not a resonance of the shock layer; the marginal ripples, which are long, are affected by the body (Sec.~\ref{sec:threshold}).

\paragraph{Oblique ripples.} According to Eq.~\eqref{eq:oblique}, turning the wavevector by an angle $\varphi$ away from the plane of the stream reduces the shear that acts on the ripple to $S\cos\varphi$, whereas the loss, which comes from the curvature, need not decrease. Quasi-parallel modes computed with a transverse wavenumber (Appendix~\ref{app:equations}) indeed grow more slowly: at $\theta=37^\circ$ on a sphere at $\chi_{37}=16$, the growth rate at $kR=\ObK$ decreases from \ObZero{} to $\ObFortyFive\,U_\infty/R$ when the wavevector is turned by $45^\circ$, and Eq.~\eqref{eq:oblique}, minus the loss of the ripple with $\varphi=0$, gives no growth beyond $\varphi=\ObAngleS^\circ$ ($\ObAngleC^\circ$ on a cylinder at $\chi_{37}=24$).

\subsection{\label{sec:threshold}Critical density ratio}

\begin{figure*}
\includegraphics[width=\textwidth]{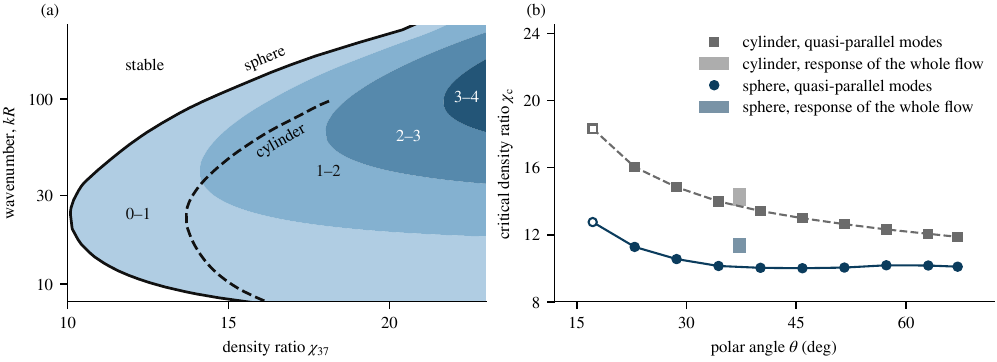}
\caption{\label{fig:threshold}Onset of the instability of bow shocks in perfect gases at Mach 10. (a) Growth rate of the quasi-parallel modes of a sphere at $\theta=37^\circ$, in units of $U_\infty/R$ (shades), against the density ratio $\chi_{37}$ at this position and the wavenumber $k$. Solid line: neutral curve, extrapolated for each ripple from the density ratios at which it grows (Appendix~\ref{app:numerics}); dashed line: that of a cylinder, which stops where this extrapolation would need density ratios beyond those computed. (b) Critical density ratio $\chi_{\mathrm{c}}$ against the polar angle $\theta$: density ratio at this position at which the largest growth rate of the quasi-parallel modes vanishes, by the extrapolation of Sec.~\ref{sec:threshold}. Open symbols: indicative values at the position closest to the nose, where the ripples are longest compared with the distance to the axis (about a third of it or more) and the extrapolation is longest. Bars at $\theta=37^\circ$: density ratio there beyond which the whole flow amplifies upstream disturbances of density, for frequencies from 8 to $18\,U_\infty/R$.}
\end{figure*}

So far, the density ratio $\chi$ was given, and the question was how fast ripples grow. I now reverse the question and look for the density ratio that a bow shock must exceed for ripples to grow. The shear-driven growth increases with $\chi$, whereas the loss varies much less. Their balance defines, at each position, a critical density ratio $\chi_{\mathrm{c}}$.

I define $\chi_{\mathrm{c}}$ from the unstable side: at each position, the largest growth rate of the quasi-parallel modes is extrapolated linearly to zero from the two lowest density ratios at which it exceeds both the strain rate $a_{\mathrm{w}}$ of the steady flow at the wall and $\FloorRate\,U_\infty/R$. The reason is that a ripple that barely grows is not regular at the wall. The gas carries perturbations as $\exp(-\sigma\tau)$ [Eq.~\eqref{eq:Z}], with $\tau$ the time elapsed since it crossed the front. Where the gas approaches the wall, its normal velocity vanishes as $a_{\mathrm{w}}$ times the distance to the wall, so that $\tau$ diverges logarithmically: these perturbations vary as this distance to the power $\sigma/a_{\mathrm{w}}$, and their gradient is bounded only if $\sigma_{\mathrm{r}}\geq a_{\mathrm{w}}$. The entropy perturbations on the stagnation streamline of a blunt body are singular in the same way.\cite{MilmanKarp2026} Accordingly, the growth rates of the quasi-parallel modes converge with the number of nodes across the layer, to within about $\ConvGrow\,U_\infty/R$ (\ConvShort{} for the shortest ripple), when they exceed $a_{\mathrm{w}}$. That of a marginal ripple does not; below the threshold, in the one case tested, the mode retained changes with the numbers of nodes (Appendix~\ref{app:numerics}). With viscosity, the marginal ripple converges, and its growth rate is the one that the extrapolation assigns to it (Sec.~\ref{sec:viscous}). On spheres with $\chi_{37}\geq\ConvChi$ at $\theta=37^\circ$, $a_{\mathrm{w}}$ is \StrainLo{} to $\StrainHi\,U_\infty/R$; it is negative from $\StrainNegS^\circ$ onward on spheres and from $\StrainNegC^\circ$ onward on cylinders, where only the second condition applies.

Figure~\ref{fig:threshold}(a) shows the growth rate in the plane $(\chi_{37},k)$, with the neutral curve obtained by a similar extrapolation for each ripple (the rule of the neutral curves, Appendix~\ref{app:numerics}). At the onset, $kR$ is \OnsetKS{} on the sphere and \OnsetKC{} on the cylinder, i.e., wavelengths of \OnsetFrontS{} and $\OnsetFrontC\,R$ along the front, \OnsetDeepS{} and \OnsetDeepC{} times the depth of the shock layer there. Beyond the onset, the largest growth rate increases by $U_\infty/R$ for every \OnsetPerS{} units of $\chi_{37}$ on the sphere (shades), and every \OnsetPerC{} units on the cylinder. The threshold varies along the shock [Fig.~\ref{fig:threshold}(b)], and increases steeply toward the nose, where the shear vanishes; there, the ripples are no longer short compared with the distance to the axis, and the values are only indicative (open symbols). From $34^\circ$ to $67^\circ$, $\chi_{\mathrm{c}}={}$\SphR{} for a sphere and \CylR{} for a cylinder, where it still decreases at the last position computed. Although an axisymmetric front loses less (Sec.~\ref{sec:loss}), the thin-layer model does not account for the lower threshold of the sphere. It gives similar thresholds for both bodies, \Tts{} (shock angles of \Tbs) and \Ttc{} (\Tbc), with a fastest ripple \ThinLongLo{} to \ThinLongHi{} times longer than its layer is deep, so that its assumption of a short ripple fails there.

These values hold at Mach 10, for a body that is a wall; the condition on the body and the Mach number change them by less than one unit where a threshold can be computed. Taking the next pair of density ratios, or 0.2 or $0.5\,U_\infty/R$ instead of \FloorRate, changes $\chi_{\mathrm{c}}$ by up to about \RuleS{} on both bodies over these positions, and three calculations at $\theta=37^\circ$ with different numbers of nodes and values of $\gamma$ (Appendix~\ref{app:numerics}) agree to within \AgreeS{} (sphere) and \AgreeC{} (cylinder). The marginal ripples are long, and feel the body: over the same positions, a body that absorbs sound changes $\chi_{\mathrm{c}}$ by at most \OnAbs, and a body that holds the pressure fixed raises it by up to \OnRel{} on the sphere (\OnRelCyl{} at most on the cylinder). At Mach 20, $\chi_{\mathrm{c}}$ is higher than at Mach 10 by \MachTwentyLo{} to \MachTwentyHi; at Mach 5, it is lower by \MachFiveLo{} to \MachFiveHi{} on the sphere between $34^\circ$ and \MachFiveLast$^\circ$, and the growth rate never reaches $\FloorRate\,U_\infty/R$ on the cylinder for the values of $\gamma$ computed.

As a check that does not single out one wave or assume a short wavelength, I compute the response of the whole flow to a disturbance of the upstream density, imposed between polar angles of $26^\circ$ and $37^\circ$ at a real frequency (Appendix~\ref{app:equations}). For frequencies from 8 to $18\,U_\infty/R$, the displacement of the front between $52^\circ$ and $66^\circ$ exceeds that of a neutral wave beyond $\chi_{37}={}$\AnsFine{} for the sphere and \AncFine{} for the cylinder, depending on the frequency [bars in Fig.~\ref{fig:threshold}(b)]. These values lie up to \TgapHi{} above $\chi_{\mathrm{c}}$ at $\theta=37^\circ$ (\MidS{} and \MidC), and become \Vks{} and \Vkc{} for a disturbance of the transverse velocity. On the sphere, a difference of this size is expected: the density ratio decreases along the front, by \DropS\% from $37^\circ$ to $66^\circ$ at $\chi_{37}=12$, whereas $\chi_{\mathrm{c}}$ hardly varies, so that the quasi-parallel modes grow all the way to $66^\circ$ only if $\chi_{37}$ exceeds about \AlongS. What a given flow amplifies also involves its receptivity, which is not studied here; that of hypersonic boundary layers has been computed with fitted shocks.\cite{ZhongWang2012} At $\chi_{37}=5.6$ ($\gamma=1.4$), the disturbances decay along the front.

\subsection{\label{sec:gain}Amplification along the front}

A ripple does not stay in place: it travels along the front with the gas, and leaves the body after a time of order $R/U_\infty$. What matters is therefore how much it grows on its way. Two questions follow: whether a ripple can also grow at a fixed position (absolute instability) or only while it is carried away (convective instability, which makes the bow shock a noise amplifier);\cite{HuerreMonkewitz1990} and, in the second case, by how much it grows along the front.

\paragraph{Convective or absolute.} I apply the criterion of Briggs\cite{Briggs1964,HuerreMonkewitz1990} to the quasi-parallel modes at $23^\circ$, $37^\circ$ and $52^\circ$ on spheres and cylinders, for three values of $\gamma$ each, i.e., at the \SadN{} of these 18 positions where ripples grow. At each real frequency of the unstable band, the modes are sorted by their complex wavenumbers into waves that travel downstream and waves that travel toward the nose, for an imposed growth rate above that of every ripple. This rate is then lowered to zero (Appendix~\ref{app:equations}). A ripple grows at a fixed position if two waves of opposite kinds merge before the rate reaches zero. At \SadNone{} of the positions, which include every position at $52^\circ$ and those at $37^\circ$ on the spheres, no wave is found that travels toward the nose. There, the gas moves along the layer faster than sound over its whole depth, or nearly so (Mach number of at least \SadMachMin). At the \SadSome{} others, the layer is subsonic near the body, and such waves exist. At positive growth rates, they never merge with the downstream ones, from which they stay apart by at least \SadGap\% of their modulus; the nearest merging occurs at a negative growth rate, $-\SadPinch\,U_\infty/R$. Within the quasi-parallel assumption, no ripple thus grows at a fixed position: the instability is convective.

Taken alone, Eq.~\eqref{eq:disp} would give the opposite answer: in the limit $\chi\rightarrow\infty$, the perturbations are incompressible (Sec.~\ref{sec:limit}), and long enough ripples travel toward the nose faster than the gas moves along the front [Eq.~\eqref{eq:long}]. For $v_{\mathrm{t}}=\PinchC\,u_2$, as at $\theta=37^\circ$ on a sphere at $\chi_{37}=16$, the ripple that stays in place is about $\PinchWave\,u_2/S$ long, i.e., $\PinchR\,R$: longer than the body, and outside the local framework. This local test does not exclude a global instability, which would involve the nose; global modes were found damped on a sphere-cone.\cite{Anton2026b}

\paragraph{$N$ factor and scaling law.} The amplification of a ripple is measured by its $N$ factor, as in the $\ee^N$ method for boundary-layer transition:\cite{vanIngen1956,SmithGamberoni1956,Mack1975} the displacement of the front grows by a factor $\ee^N$ between two positions. In the limit $\chi\rightarrow\infty$, a ripple moves at the velocity $v_{\mathrm{t}}$ of the gas along the front, since its velocity relative to this gas is of the order of $u_2$ (Sec.~\ref{sec:growth}). Over a distance $\dd x$, the shock angle decreases by $\kappa\,\dd x$. Combining $\dd N=\sigma_\star\,\dd x/v_{\mathrm{t}}$ with the shear of Eq.~\eqref{eq:shear_curved}, and neglecting the loss, gives
\begin{equation}
N\approx\int_{\beta}^{\beta_{\mathrm{s}}}\frac{\sigma_\star}{S}\,\frac{(\chi-1)(\chi-2)}{\chi}\,\dd\beta',
\label{eq:hand}
\end{equation}
where $\beta_{\mathrm{s}}>\beta$ is the shock angle at the first position; the ratio $\sigma_\star/S$, about 0.5, is given in Fig.~\ref{fig:dispersion}(b). The size and curvature of the shock have dropped out: the $N$ factor is controlled by the density ratio and by the angle over which the shock turns. It increases almost linearly with $\chi$, as in the scaling law fitted by Ant\'on-\'Alvarez and Lozano-Dur\'an.\cite{Anton2026a} Equation~\eqref{eq:hand} is a scaling law, not a prediction. Only its leading order, proportional to $\chi$, is complete: it omits terms that do not depend on $\chi$ (named below), of the same order as the loss.

\begin{figure*}
\includegraphics[width=\textwidth]{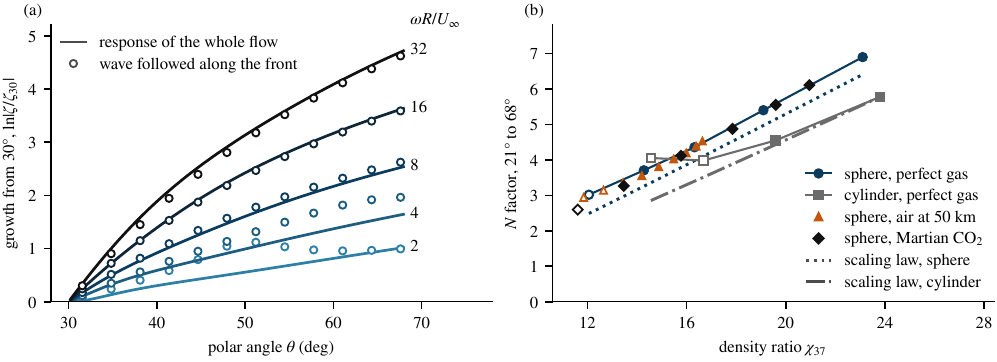}
\caption{\label{fig:nfactor}Amplification of ripples along the front at Mach 10. (a) Growth of the displacement $\zeta$ of the front from $\theta=30^\circ$ on a sphere at $\chi_{37}=23$, for five real frequencies $\omega$ one octave apart, in units of $U_\infty/R$. Lines: response of the whole flow to a disturbance of the upstream density centered at $21^\circ$ and negligible beyond $30^\circ$; circles: wave followed along the front. (b) $N$ factor (growth by $\ee^N$) of the displacement from $21^\circ$ to $68^\circ$, at the most amplified frequency, against the density ratio $\chi_{37}$ at $\theta=37^\circ$; it includes the kinematic part of Sec.~\ref{sec:gain}. Symbols: wave followed along the front; open symbols: the wave cannot be isolated from others, and $N$ is indicative. Circles and squares: sphere and cylinder in perfect gases, with the leading-order scaling law of Eq.~\eqref{eq:hand} (dotted and dash-dotted lines). Triangles and diamonds: spheres in air and in carbon dioxide at chemical equilibrium (Sec.~\ref{sec:entry}).}
\end{figure*}

\paragraph{Wave followed along the front.} At a real frequency $\omega$, I follow a quasi-parallel mode along the front by solving for its complex wavenumber, including the slow change of shape of the wave (Appendix~\ref{app:equations}). The growth is integrated from a fixed polar angle rather than from the neutral point, because the wave cannot be isolated from others close to the nose. Following a single wave makes sense only if its wavenumber is well separated from those of the other waves of the same frequency, which holds for the spheres with $\chi_{37}\geq\ClearS$ and the cylinders with $\chi_{37}\gtrsim\ClearC$.

To test this construction, I compare it with the response of the whole flow to a disturbance imposed upstream of the positions considered [Appendix~\ref{app:equations}; Fig.~\ref{fig:setup}(b) shows such a response]. This response does not single out a wave, although the disturbance is given the phase of this one. For \ConfN{} cases with frequencies of at least $\ConfFreqLo\,U_\infty/R$ [four on a sphere at $\chi_{37}=23$, three of them in Fig.~\ref{fig:nfactor}(a); a sphere at $\chi_{37}=16$; a cylinder at $\chi_{37}=24$], the logarithm of the displacement increases by \ConfLo{} to \ConfHi{} between $37^\circ$ and $66^\circ$ in the response. The wave followed along the front gives the same increase to within \ConfGap. At 2 and $4\,U_\infty/R$, where the ripple is no longer short compared with the distance over which the flow changes, the two differ by up to \ConfGapLow{} over this interval [more from $30^\circ$, Fig.~\ref{fig:nfactor}(a)]. For $\omega\geq\ConfFreqLo\,U_\infty/R$ and over this interval, the growth of a wave followed along the front is thus that of the linear response of the whole flow; the part of $N$ gained closer to the nose is not tested.

Figure~\ref{fig:nfactor}(b) shows how $N$ increases with the density ratio for a sphere and a cylinder in perfect gases, from $21^\circ$ to $68^\circ$ and at the most amplified frequency (filled symbols: isolated waves). At lower density ratios (not shown), the wave followed on the sphere is never isolated ($\chi_{37}={}$\LowSeen), and none grows at $\theta=37^\circ$ on the cylinders with $\chi_{37}\leq\LowNoneC$. Among the waves followed along a sphere at $\chi_{37}=23$, the amplification is largest, with a flat maximum, near $\omega\approx\SatFreq\,U_\infty/R$. For the isolated waves, the scaling law of Eq.~\eqref{eq:hand} is lower than the computed $N$ by \Nlaws{} on the sphere, and by at most about \Nlawc{} on the cylinder. Three neglected terms partly cancel: the loss; the drift of the ripples against the gas, at $\PinchGroup\,u_2$ for the packet of the fastest ripples in the limit $\chi\rightarrow\infty$, which lengthens their stay on the front; and a kinematic growth of the displacement caused by the turning of the front. Since $\zeta=v'/(\ii ku_1)$ and $ku_1=\omega\tan\beta$ at a given frequency, $\ln|\zeta|$ gains $\ln(\tan\beta_{\mathrm{s}}/\tan\beta)$ relative to $\ln|v'|$ whatever the density ratio, i.e., about \NKin{} between these angles on the sphere at $\chi_{37}=23$. This part of $N$ is not a growth of the perturbation velocity.

\paragraph{Straight flanks.} On a sphere-cone or a blunted wedge, the front is straight along the flank and the shear vanishes just behind it, so that Eq.~\eqref{eq:hand} predicts no growth there. Disturbances computed on such bodies nevertheless reach large amplitudes:\cite{HornungLemieux2001,Anton2025} the gas is still sheared deeper in the layer, where the vorticity created near the nose is carried along. Straight flanks are left out of this study.

\section{\label{sec:viscous}Effect of viscosity}

Viscosity diffuses the vorticity shed by the front, and should therefore weaken the ripples. I isolate this damping: the gas slides on the body without friction or heat flux, so that no boundary layer forms. A real boundary layer, of thickness $\sim R/\sqrt{\Rb}$ with $\Rb$ defined below, is about as thick as the ripple scale $u_2/S$ at $\Rb=10^4$; its effect is left out of this study.

Let $\nu_2$ be the kinematic viscosity just behind the front. A ripple of a sheared front has one length scale, $u_2/S$, and one velocity scale, $u_2$, which define the shear Reynolds number,
\begin{equation}
\Rs\equiv\frac{u_2^2}{\nu_2S}.
\label{eq:Res}
\end{equation}
It is also the ratio of $u_2/S$ to the viscous length $\nu_2/u_2$, which sets the thickness of the shock. For a blunt body of radius $R$, let $\Rb\equiv\rho_1U_\infty R/\mu_2$ be the Reynolds number of the body, based on the density $\rho_1$ and velocity $U_\infty$ of the stream and on the dynamic viscosity $\mu_2$ behind the \emph{normal} shock. With the shear of Eq.~\eqref{eq:shear_curved},
\begin{equation}
\Rs\simeq\frac{\sin^2\beta}{\kappa R\,\cos\beta}\;\frac{\Rb}{(\chi-1)(\chi-2)}.
\label{eq:Rebody}
\end{equation}
At a given Reynolds number of the body, ripples are more viscous when the density ratio is higher, because they are shorter.

The problem of Sec.~\ref{sec:limit} can still be solved when viscosity is added (Appendix~\ref{app:viscous}). For $\chi\rightarrow\infty$ and to first order in $1/\Rs$, Eq.~\eqref{eq:disp} becomes
\begin{multline}
\left(\sigma+2\nu_2k^2\right)\int_0^\infty\exp\Big[-(\sigma+ku_2)\,\tau\\
+\tfrac{\ii}{2}kS\,(u_2-2\nu_2k)\,\tau^2-\tfrac13\nu_2k^2S^2\tau^3\Big]\dd\tau=1.
\label{eq:viscdisp}
\end{multline}
The term in $\tau^3$ is the main damping term. At an earlier time $\tau'$, the vorticity that acts on the front after a time $\tau$ had a wavenumber $kS(\tau-\tau')$ \emph{across} the wake, which the shear has since removed. Viscosity damped it at the rate $\nu_2k^2S^2(\tau-\tau')^2$, which integrates to the term in $\tau^3$. Shear thus enhances viscous damping, a classical result of Kelvin.\cite{Kelvin1887} The other two terms, from the viscous stress at the front and from the diffusion of vorticity across the wake, partly cancel. For $\Rs\gg1$, the largest growth rate decreases as
\begin{equation}
\sigma_\star\simeq\left(\Gstar-\frac{\Vslope}{\Rs}\right)S,
\label{eq:viscmax}
\end{equation}
an expansion that should be used only for $\Rs\gtrsim10$: at this bound, it gives $\Vaten\,S$, versus $\Vrten\,S$ for Eq.~\eqref{eq:viscdisp}.

\begin{figure*}
\includegraphics[width=\textwidth]{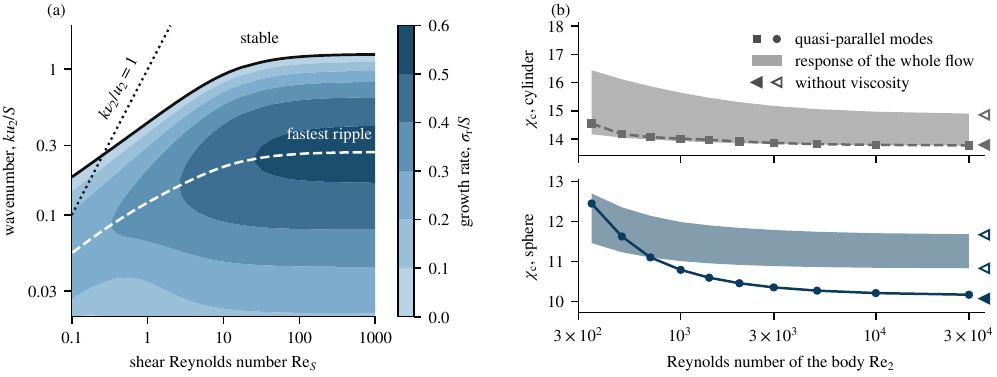}
\caption{\label{fig:viscous}Effect of viscosity on the ripples. (a) Growth rate of a sheared front for $\chi\rightarrow\infty$ (shades), against the shear Reynolds number of Eq.~\eqref{eq:Res} and the wavenumber: Eq.~\eqref{eq:viscdisp} for $\Rs>20$, direct numerical solution below (Appendix~\ref{app:viscous}). Solid line: neutral curve. Dashed line: fastest ripple. Dotted line: $k\nu_2/u_2=1$, above which ripples would be shorter than the thickness of the shock; the growth rates are indicative below $\Rs\approx5$. (b) Critical density ratio $\chi_{\mathrm{c}}$ at $\theta=37^\circ$ on a cylinder (top) and a sphere (bottom) at Mach 10 (perfect gases, no boundary layer), against the Reynolds number of the body, $\Rb=\rho_1U_\infty R/\mu_2$: quasi-parallel modes (symbols) and response of the whole flow [bands, defined as the bars of Fig.~\ref{fig:threshold}(b)]. Triangles at the right edge: same programs without viscosity (filled: modes; open: edges of the bands; on the cylinder, the lower edge coincides with the modes).}
\end{figure*}

Figure~\ref{fig:viscous}(a) shows the growth rate in the plane $(\Rs,k)$. Short ripples are the most affected: when $\Rs$ decreases, the unstable range shrinks and the fastest ripple becomes longer (dashed line). This model has no critical Reynolds number: the viscous terms vary as $\nu_2k^2$, whereas the growth rate of long ripples varies as $\sqrt k$ [Eq.~\eqref{eq:long}], so that sufficiently long ripples always grow. The fastest one still grows at $\Vrone\,S$ for $\Rs=1$. The model itself fails first, because a front can be treated as a discontinuity only if the ripples are much longer than $\nu_2/u_2$: below $\Rs\approx\VlineRs$, some unstable ripples lie above the dotted line of Fig.~\ref{fig:viscous}(a). I also compute the sheared front with the complete viscous structure of the shock: the Navier--Stokes equations hold from the stream to the wake and no jump condition is used (normal Mach number of 60, viscosity proportional to the temperature to the power 0.7; Appendix~\ref{app:numerics}). The growth rate differs from that of the discontinuous front by at most \Srten\% at $\Rs=10$ and $k=0.4\,S/u_2$, for $\chi$ from 11 to 41; below $\Rs\approx5$, the results are only indicative.

On bow shocks without a boundary layer, viscous damping is not the limiting factor when $\Rb\gtrsim10^4$. To show it, I recompute the quasi-parallel modes (Sec.~\ref{sec:whole}) of spheres and cylinders with the compressible Navier--Stokes equations between the front and the body, the same law of viscosity, and a Prandtl number of 0.72. The jump conditions include the viscous stress and the heat flux behind the front. For $\chi_{37}>15$ and $\Rs>10$, the decrease of the largest growth rate at $\theta=37^\circ$ is \Vs{} times that of Eq.~\eqref{eq:viscdisp} for spheres, and \Vc{} times for cylinders; closer to the threshold, on spheres with $\chi_{37}<15$, it is up to \Vw{} times that value. With viscosity, the marginal ripple converges (Appendix~\ref{app:numerics}): at $\Rb=10^4$ and $10^5$, a ripple of the sphere at $\chi_{37}=\VregChi$ grows at \VregRateLow{} and $\VregRate\,U_\infty/R$, within $\VregGap\,U_\infty/R$ of the straight line whose extrapolation gives $\chi_{\mathrm{c}}$. This critical density ratio, obtained by the rule of the neutral curves of Fig.~\ref{fig:threshold}(a) (Appendix~\ref{app:numerics}), hardly depends on the Reynolds number of the body over a wide range [Fig.~\ref{fig:viscous}(b)]. For $\Rb\geq10^4$, it differs from its value without viscosity by at most \VupMax, and the density ratio beyond which the whole flow amplifies upstream disturbances, computed with the same equations, differs by at most \VupFlow{} (bands). At $\Rb=\VlowRe$, $\chi_{\mathrm{c}}$ is higher by \VlowS{} (sphere) and \VlowC{} (cylinder); $\Rs$ is then only \VlowRs{} at the density ratios that set this threshold, which below $\Rb=10^3$ depends on the rule of extrapolation, by up to \VruleLow. At $\Rb=\VlowRe$, a boundary layer of thickness $\sim R/\sqrt{\Rb}$ would be comparable in thickness to the shock layer of a sphere.

\section{\label{sec:applications}Applications and comparison with published data}

The sheared-front problem requires only the density ratio $\chi$ and the shear $S$; thresholds and $N$ factors also require the steady flow of each body. I now compare these results with published experiments and simulations of bow shocks, in which the shear comes from the curvature of the front, apply them to dissociating gases, and compare them with models of galactic spiral arms, in which the shear comes from rotation.

\subsection{\label{sec:lab}Bow shocks of rounded bodies}

Four published studies of rounded bodies reach high density ratios. None gives a wavelength, a growth rate or a frequency of the ripples, and no experiment controlled or measured the disturbances. What can be checked is whether the shock appears smooth or deformed at a given density ratio, and even this is indirect: $\chi_{\mathrm{c}}$ is where ripples \emph{begin} to be amplified, not where they become visible. From $21^\circ$ to $68^\circ$ on a sphere, the displacement of the front grows by factors of about \GainFactor{} [Fig.~\ref{fig:nfactor}(b); kinematic part of Sec.~\ref{sec:gain} included] at $\chi_{\mathrm{n}}={}$\GainNose{} ($\chi_{37}={}$\GainFlank); what is seen depends on the disturbances. Published density ratios are those at the nose, $\chi_{\mathrm{n}}$, which exceeds $\chi_{37}$ by \NoseOverLo{} to \NoseOverHi\% in the perfect gases of Fig.~\ref{fig:nfactor}(b), and by up to \NoseOverGas\% in carbon dioxide at equilibrium. In terms of $\chi_{\mathrm{n}}$, the whole flow of a sphere in a perfect gas amplifies disturbances of the upstream density beyond \AnsNose{} (Sec.~\ref{sec:threshold}). The values of $\chi_{\mathrm{n}}$ called estimated are mine, from the published Mach number and gas (vibrations in equilibrium, no dissociation).

\paragraph{Spheres fired into carbon dioxide and propane.} \citet{HornungLemieux2001} fired 25~mm spheres and took one shadowgraph per shot:\cite{Lemieux1999} the shock is smooth at $\chi_{\mathrm{n}}=12$ and 13 and strongly deformed at 17 and 20. A visible deformation thus sets in a few units above $\chi_{\mathrm{c}}$, and the smooth shocks lie where the whole flow starts to amplify. This is compatible with the theory, but so is any threshold below 17. Two things remain unknown. First, a convective instability amplifies disturbances but does not create them, and projectiles fly in a gas at rest: the seed of their ripples was not identified (\citet{Lemieux1999} invoked the boundary layer). Second, the depth $u_2/S$ of a ripple is a fraction of a millimeter on such projectiles; whether the gas reaches equilibrium over this distance was not examined, and these values of $\chi_{\mathrm{n}}$ assume that it does.

\paragraph{Spheres fired into CCl$_2$F$_2$.} For the 27~mm spheres of Baryshnikov \textit{et al.},\cite{Baryshnikov2016} the shock is deformed beyond a Mach number that depends on the pressure of the gas. The shock that they show at the onset (Mach 5.5 at $8\times10^4$~Pa) corresponds to an estimated $\chi_{\mathrm{n}}\approx\Fron$, above $\chi_{\mathrm{c}}$, but their neutral curve lies at lower Mach numbers at this pressure and falls to Mach 2.8 above $10^5$~Pa, i.e., $\chi_{\mathrm{n}}\approx\Frlow$, well below $\chi_{\mathrm{c}}$. No deformation is reported below $10^4$~Pa. The disturbances appear immediately behind the shock, ahead of the body, and their amplitude decreases at higher velocities, whereas the $N$ factor increases with the density ratio. The state of the gas was not measured. In a gas without relaxation or decomposition, the density ratio and the shear do not depend on the pressure, whereas the chemical decomposition of the gas, to which these authors attribute the deformation, does: the present theory does not explain these observations.

\paragraph{Spheres and hemispheres in an expansion tube and two wind tunnels.} \citet{Miller1975} measured the shock shape in five gases, up to $\chi_{\mathrm{n}}=\PubMillerTop$ in carbon dioxide, and mentions no ripple. In air and carbon dioxide, however, the shock stood \PubMillerOff\% farther from the sphere than predicted at equilibrium. Miller attributes this mainly to a gas out of equilibrium in the shock layer, which implies a density ratio there lower than the equilibrium values of $\chi_{\mathrm{n}}$; the gases close to equilibrium, whose measured shapes agree with steady predictions, gave $\chi_{\mathrm{n}}\leq\PubMillerPerfect$, still above the threshold. Ripples were not looked for on the schlieren or shadowgraph images (one per run in the expansion tube), and the disturbances were not measured; those required are not small. By the linear response of the whole flow of a sphere of radius \SeedRadius~cm at $\chi_{37}=\SeedFlank$ (Appendix~\ref{app:numerics}), disturbances of the transverse velocity with wavelengths of 0.25 to $4\,R$ would have to reach about \SeedNeed\% of $U_\infty$ or more to displace the front at $\theta=60^\circ$ by the \SeedRead~mm to which shock positions were read on other models in the same tube.\cite{Miller1974}

\paragraph{Simulations of spheres in a forced stream.} \citet{Lemieux1999} and \citet{HornungLemieux2001} simulated two spheres in a perfect gas with an oscillation of the upstream transverse velocity of 0.5\% of $U_\infty$: the shock was smooth at Mach 5.5 with $\gamma=1.13$ (estimated $\chi_{\mathrm{n}}=\PubSimS$), close to $\chi_{\mathrm{c}}$, and deformed at Mach 10 with $\gamma=1.07$ ($\chi_{\mathrm{n}}=\PubSimD$), well above it. This is compatible with the threshold. The displacement of the front was not reported, however, and for the same disturbance the linear response of the whole flow gives a displacement below $\HLz\,R$ at $\theta=60^\circ$ in both cases, at most about \HLpart\% of the depth of the shock layer there: linear growth does not explain the deformed shock. I cannot tell whether the difference comes from nonlinear effects or from ripples generated by the scheme, whose noise is 0.3\% in density.\cite{HornungLemieux2001}

\paragraph{Other bodies.} Bodies with a straight flank (blunted wedges,\cite{Lemieux1999,HornungLemieux2001,Kirk2009} capsules and sphere-cones\cite{Anton2025,Anton2026a}) are not covered (Sec.~\ref{sec:gain}). Their simulations nevertheless give thresholds of the same order: disturbances reach large amplitudes beyond a density ratio of about 14 on blunted wedges and sphere-cones,\cite{HornungLemieux2001} and the flow behind the shock of a capsule becomes chaotic beyond 13;\cite{Anton2025} the order-of-magnitude estimate of \citet{Ohnishi2015} is about 10. Bodies with a flat face or sharp edges\cite{Ohnishi2015,Kikuchi2017} are not covered either: their shocks are unstable at $\chi_{\mathrm{n}}$ as low as \PubFlat{} (a simulation and an experiment, respectively), an instability attributed to the sound emitted at the edge.

\paragraph{A check for simulations.} Unlike a ripple generated by a shock-capturing scheme,\cite{Quirk1994,Sidharth2026} a ripple caused by the present instability does not grow where the shock layer carries no shear, i.e., behind planar shocks and at the nose of bow shocks, nor well below the critical density ratio of a rounded body. Its wavelength (Sec.~\ref{sec:whole}) does not depend on the grid, and a simulation must resolve it, as well as the depth $u_2/S$ of the ripple, about a hundredth of the nose radius: a numerical dissipation equivalent to $\Rs\lesssim10$ would lower the growth rate by more than 10\% (Sec.~\ref{sec:viscous}).

\paragraph{Summary.} The published cases are compatible with the threshold but do not test it. On rounded bodies, deformed shocks are reported a few units above $\chi_{\mathrm{c}}$ and, except in a decomposing gas, not below it; where a shock is reported smooth above $\chi_{\mathrm{c}}$, whether ripples should have been visible depends on disturbances that were not measured. The deformed shocks of a decomposing gas\cite{Baryshnikov2016} are not explained.

\subsection{\label{sec:entry}Dissociating gases}

In cold air, the density ratio cannot exceed 6. This limit is below the threshold of the bodies considered here, which is consistent with the absence of ripples in supersonic flight. Dissociation raises the density ratio during atmospheric entry. To find out whether the density ratio alone still controls the ripples, I compute the bow shock of a sphere in air at an altitude of 50~km (6 to 10~km/s) and in the carbon dioxide of the Martian atmosphere (2.6 to 5~km/s, upstream density of $3.5\times10^{-4}$~kg/m$^3$), both in chemical equilibrium (Appendix~\ref{app:numerics}). At \ngas{} positions along these shocks, with $\chi$ between \Nglow{} and \Nghigh, the thin-layer model, in which the gas is replaced by a perfect gas of the same density ratio, predicts the growth rates of the quasi-parallel modes as accurately as for perfect gases: the difference is \mbox{$(\Egmean\pm\Egstd)\,U_\infty/R$}, the same after rounding.

Plotted against the density ratio at the nose, the $N$ factors of the three gases do not collapse onto one curve: in air, $\chi_{\mathrm{n}}$ even decreases beyond 8.5~km/s, whereas $N$ keeps increasing with the velocity. They collapse when the ratio is taken on the flank, where the ripples grow [Fig.~\ref{fig:nfactor}(b)]:
\begin{equation}
N\approx\Fslope\,\chi_{37}-\Fcut,
\label{eq:fit}
\end{equation}
with a standard deviation of \Fstd{} over the \Fn{} spheres for which the wave is isolated (filled symbols), for $\chi_{37}$ between \Flow{} and \Fhigh. This is a fit and not a derivation; it includes the kinematic part of Sec.~\ref{sec:gain}, and does not vanish at the critical density ratio. Different gases should thus be compared by their density ratio on the flank. The carbon dioxide of Mars reaches these density ratios at lower velocities than air, in line with the expectation of \citet{Kirk2009} and the result of Ref.~\onlinecite{Anton2026a} that entry is more prone to this instability on Mars than on Earth.

These results assume chemical equilibrium inside the ripple, whose depth $u_2/S$ is about a hundredth of the nose radius. With the reaction rates of Ref.~\onlinecite{Park1993}, the relaxation length of air at an altitude of 50~km equals this depth for nose radii of \DaHi{} to \DaLo~m, for velocities of 6 to 10~km/s (Appendix~\ref{app:numerics}). For smaller bodies, the density ratio felt by the ripples is lower, down to \DaFrozenLo{}--\DaFrozenHi{} without dissociation, which is below the threshold. Finite-rate chemistry is left for a later study.

\subsection{\label{sec:arms}Galactic spiral arms}

Spiral arms provide the opposite case: the front is nearly straight, and the stream is sheared by rotation. The interstellar gas crosses the spiral arms of a galaxy through shocks. It cools efficiently, so that it can be treated as isothermal,\cite{Kim2014} and the density ratio is the square of the normal Mach number. The shear follows from Eq.~\eqref{eq:shear_disk}.

I compute the modes of the flow of Kim, Kim, and Kim,\cite{Kim2014} restricted to a single passage through the arm: the gas arrives undisturbed at the front. The strength of the arm is measured by the parameter $F$ of these authors, the ratio of the spiral to the axisymmetric gravitational force. Table~\ref{tab:disc} compares four results. The sheared-front problem at the density ratio of each arm, with its rotation, gives the growth rate of a single passage to within \ArmFrontHi\% at $F=5\%$ and 10\%, and the wavenumbers to within about 25\%. At $F=3\%$, the arm is close to marginal stability, and the small growth rate is \ArmFrontLo\% too high. Equation~\eqref{eq:disp} itself gives an accurate growth rate only for the strongest arm, $\chi=34$. Compared with the rates that I read from the dispersion relations published for the periodic flow, the sheared-front problem is within \ArmPubHi\% at $F=5\%$ and 10\%, and \ArmPubLo\% too low at $F=3\%$.

\begin{table}
\caption{\label{tab:disc}Largest growth rate (in units of the rotation rate $\Omega$) and its wavenumber (in units of $\Omega/c$, with $c$ the sound speed) for the spiral arms of Kim, Kim, and Kim,\cite{Kim2014} of strength $F$ (spiral over axisymmetric gravitational force) and density ratio $\chi$: Eq.~\eqref{eq:disp} (limit); sheared-front problem at this $\chi$, with rotation (front); modes of the computed flow for a single passage through the arm (single); and rates published for the periodic flow\cite{Kim2014} (periodic).}
\begin{ruledtabular}
\begin{tabular}{lccccccccc}
 & & \multicolumn{4}{c}{$\sigma_{\mathrm{r}}/\Omega$} & & \multicolumn{3}{c}{$kc/\Omega$}\\ \cline{3-6}\cline{8-10}
$F$ & $\chi$ & limit & front & single & periodic & & limit & front & single\\ \colrule
\tabArms
\end{tabular}
\end{ruledtabular}
\end{table}

These results help to delimit the three explanations proposed for the wiggle instability. (i) \emph{Kelvin--Helmholtz instability.} Wada and Koda,\cite{WadaKoda2004} \citet{Sormani2017} for their strongest arm, and \citet{Mandowara2022} attributed the instability to the sheared gas behind the front. When I hold the front in place as in Sec.~\ref{sec:whole}, every mode decays at $F=5\%$; at $F=10\%$, long ripples still grow, but \ArmRatio{} times more slowly than the fastest ripple of a free front (at most $\ArmHeld\,\Omega$). The deformation of the front is thus what makes the instability strong, in line with the linear stability of the sheared gas alone found by Dwarkadas and Balbus.\cite{DwarkadasBalbus1996} (ii) \emph{Vorticity of the deformed front.} \citet{Kim2014} showed that a deformed front generates vorticity, which accumulates over repeated passages through the arms. The present mechanism has the same source of vorticity, but does not need repeated passages: these matter only for the weakest arm (last two columns of growth rates in Table~\ref{tab:disc}). (iii) \emph{Periodicity.} \citet{Sormani2017} showed that periodic shocks can be unstable even without shear; the growth that remains with a single passage is close to that of the sheared front for the two stronger arms.

Three reservations apply. The density ratio beyond which a sheared front is unstable is not universal, since it depends on the vorticity of the upstream flow: in a disk in Keplerian rotation, with a uniform upstream density, the sheared front is unstable only beyond $\chi\approx\Dcrit$, whereas the arm with $F=3\%$ is unstable at $\chi=5.6$. Magnetic fields weaken the wiggle instability, mainly by reducing the compression of the gas at the shock,\cite{Kim2015} and the self-gravity of the gas contributes to the spurs of simulated arms.\cite{KimOstriker2006} With both and a corrugated front, the normal modes of a spiral shock can grow by contraction of the gas along the magnetic field under its own gravity (feathering instability).\cite{LeeShu2012} Neither is included here. Finally, three-dimensional simulations disagree on whether the instability survives the vertical structure of the disk,\cite{KimOstriker2006,Wada2008} which the present results do not settle.

\section{\label{sec:discussion}Conclusions}

This paper addresses the linear stability of a shock front followed by a sheared flow, for ripples that are short compared with the scale of the flow along the front.
\begin{enumerate}
\item \emph{Mechanism and scalings.} A deformed front sheds vorticity, and the shear keeps this vorticity in phase with the ripple. At high density ratio, only the shear $S$ and the normal velocity $u_2$ behind the front matter [Eq.~\eqref{eq:disp}]: growth rates scale as $S$ and wavelengths as $u_2/S$, whatever the origin of the shear. Without rotation, an oblique ripple feels only the component of the shear along its wavevector. At the density ratios of bow shocks, Eq.~\eqref{eq:disp} is not quantitative [Fig.~\ref{fig:dispersion}(b)]. The sheared-front problem, solved numerically, remains unstable without sound, and the wavenumber of the fastest ripples of bow shocks at $\theta=37^\circ$ is \QfrontSLo{}--\QfrontSHi{} (spheres) or \QfrontCLo{}--\QfrontCHi{} (cylinders) times that of the sheared front.
\item \emph{Threshold.} The curvature of a bow shock creates the shear, but also lowers the growth rate by an amount that depends only weakly on the density ratio. Ripples grow only beyond a critical density ratio, computed locally by extrapolation from the ripples that grow: about \Sph{} on the flank of a sphere and \Cyl{} on that of a cylinder at Mach 10, beyond $34^\circ$ from the nose. The rule of extrapolation fixes this ratio to within about \RuleS; a body that holds the pressure fixed raises it by up to \OnRel, and the whole flow amplifies disturbances of the upstream density beyond $\chi_{37}={}$\Ans{} (sphere) and \Anc{} (cylinder).
\item \emph{Amplification.} At the positions tested, no ripple grows at a fixed position: ripples are amplified as they travel along the front, as in the linear response of the whole flow between $37^\circ$ and $66^\circ$. The $N$ factor increases almost linearly with the density ratio on the flank, for perfect gases as for air and carbon dioxide in equilibrium.
\item \emph{Viscosity.} Viscosity damps the shortest ripples first. Without a boundary layer, it is not the limiting factor when the Reynolds number of the body exceeds $10^4$.
\end{enumerate}
These results are consistent with the smooth bow shocks of cold air, where $\chi\leq6$, and compatible with the deformed shocks of spheres fired into heavy gases;\cite{HornungLemieux2001} no experiment reports the wavelength or the growth of the ripples. The rippled bow shocks of aerodynamics and the wiggling spiral arms of astrophysics can result from the same instability.

The theory is linear and local: it gives the onset and the growth of short ripples at each position, but neither their amplitude, which depends on the disturbances (not identified for projectiles in a gas at rest), on receptivity and on nonlinear effects, nor a global instability. The shear must touch the front, which excludes straight flanks. The boundary layer is left out, and the gas is in equilibrium, which requires nose radii well above a meter for air at 50~km. For spiral arms, the gas is isothermal, without a magnetic field, self-gravity or vertical structure. The theory does not explain the deformed shocks of spheres in a decomposing gas, whose onset depends on the pressure,\cite{Baryshnikov2016} or the amplitude reached in one simulation of a sphere in a forced stream.

Nonlinear simulations that resolve the predicted wavelength and experiments with a controlled disturbance of the stream would test these predictions.

\begin{acknowledgments}
An artificial intelligence assistant (Claude, Anthropic) was used under the direction of the author to derive and check equations, write and run the programs of the linear calculations, search the literature, and draft this manuscript. The main results were recomputed by separate instances of the same tool, without access to the original programs, which does not amount to an independent validation. The author takes responsibility for the content of this paper.
\end{acknowledgments}

\section*{Author Declarations}

\subsection*{Conflict of Interest}
The author has no conflicts to disclose.

\subsection*{Author Contributions}
\textbf{William B\'ethune}: Conceptualization; Formal analysis; Investigation; Methodology; Software; Supervision; Validation; Writing -- original draft; Writing -- review \& editing.

\section*{Data Availability}
The data that support the findings of this study are available from the corresponding author upon reasonable request.

\appendix
\section{\label{app:viscous}Dispersion relation of a sheared front}

This appendix derives the main result in three stages: the sheared-front problem at finite density ratio, Eqs.~\eqref{eq:red1}--\eqref{eq:bcv}, with its numerical solution; its limit for $\chi\rightarrow\infty$, with viscosity; and the solution of this limit, which gives Eq.~\eqref{eq:disp} without viscosity and Eq.~\eqref{eq:viscdisp} with it.

\subsection{Governing equations}

The inviscid gas obeys the Euler equations\cite{LandauLifshitz1987} for the density $\rho$, the velocity $\bm V$ and the pressure $P$; the pressure obeys $\partial_tP+\bm V\cdot\nabla P=-\rho c^2\,\nabla\cdot\bm V$, where $c$ is the sound speed. For astrophysical disks, the momentum equation also contains the Coriolis acceleration $-2\bm\Omega\times\bm V$, with $\bm\Omega$ the rotation vector, and an external force. The shock is a discontinuity. Let $\bm n$ be its unit normal, $w$ its normal velocity, and $[X]\equiv X_2-X_1$ the jump of $X$ from the upstream state (1) to the downstream state (2). Mass, momentum and energy are conserved across it (Rankine--Hugoniot conditions),
\begin{equation}
\begin{aligned}
{}[\rho(V_{\mathrm{n}}-w)]&=0, & [P+\rho(V_{\mathrm{n}}-w)^2]&=0,\\
[\bm V_{\mathrm{t}}]&=\bm 0, & \big[h+\tfrac12(V_{\mathrm{n}}-w)^2\big]&=0,
\end{aligned}
\label{eq:rankine}
\end{equation}
where $h$ is the specific enthalpy, and $V_{\mathrm{n}}$ and $\bm V_{\mathrm{t}}$ are the velocity components normal and tangential to the front.

\subsection{Sheared-front problem}

I use Cartesian coordinates in the frame moving at the velocity $v_{\mathrm{t}}$ along the front: $x$ along the steady front and $y$ across it, toward the downstream side [Fig.~\ref{fig:mode}(a)]. Near the front, the steady flow has the velocity $V=-Sy$ along $x$ and $u_2$ along $y$, the density $\rho_2$ and the sound speed $c_2$; its other gradients are smaller by a factor $\chi$ (Sec.~\ref{sec:ordering}) and are omitted: this flow is steady only at leading order in $1/\chi$, unless a force maintains the shear. The rotation vector is perpendicular to the plane $(x,y)$.

\emph{Linearized equations.} For perturbations proportional to $\exp(\sigma t+\ii kx)$, the rate of change following the steady flow is $D\equiv\sigma-\ii kSy+u_2\partial_y$. Linearizing the pressure equation gives Eq.~\eqref{eq:red1}, and the two components of the momentum equation give Eqs.~\eqref{eq:red2} and \eqref{eq:red3}, with $\partial_yV=-S$. The perturbation of density does not appear, because the gradient of the steady pressure is omitted.

\emph{Front.} The front is displaced to $y=\zeta\exp(\sigma t+\ii kx)$. To first order, its normal velocity is $w=\sigma\zeta$, its unit normal is $(-\ii k\zeta,1)$ and its unit tangent $(1,\ii k\zeta)$. The upstream flow is not perturbed: relative to the front, its normal velocity is $u_1-\sigma\zeta$. For a strong shock in a perfect gas, the conditions of Eq.~\eqref{eq:rankine} give a constant density ratio $\chi$ and a pressure $(1-1/\chi)\rho_1(u_1-\sigma\zeta)^2$ behind the front. The gas leaves the front at the relative velocity $(u_1-\sigma\zeta)/\chi$, i.e., at $u_2+(1-1/\chi)\sigma\zeta$ in the frame considered. Subtracting the steady values gives Eqs.~\eqref{eq:bcu} and \eqref{eq:bcp}. For an isothermal shock of sound speed $c$, the gas leaves the front at the relative velocity $c^2/(u_1-\sigma\zeta)$ with the pressure $\rho_1(u_1-\sigma\zeta)^2$, which gives $u'=(1+1/\chi)\sigma\zeta$ and $P'=-2\rho_2u_2\sigma\zeta$. The velocity along the tangent is continuous. At the displaced front, it equals $-S_1\zeta+\ii k\zeta u_1$ upstream, with $S_1$ the shear of the upstream flow, and $-S\zeta+v'+\ii k\zeta u_2$ downstream, which gives Eq.~\eqref{eq:bcv}.

\emph{Compressibility.} For a strong shock in a perfect gas, $c_2^2=\gamma(1-1/\chi)\rho_1u_1^2/\rho_2$ and $\gamma=(\chi+1)/(\chi-1)$, so that $(u_2/c_2)^2=1/(\chi+1)$. For an isothermal shock, $(u_2/c_2)^2=1/\chi$.

\emph{Oblique ripples.} Let the ripple be $\exp(\sigma t+\ii k_xx+\ii k_\perp x_\perp)$, with $x_\perp$ along the front and across the shear, $v_\perp'$ the velocity perturbation along $x_\perp$, and no rotation. Then $D=\sigma-\ii k_xSy+u_2\partial_y$, the divergence in Eq.~\eqref{eq:red1} gains the term $\ii k_\perp v_\perp'$, and the momentum equation along $x_\perp$ is $D\,v_\perp'+(\ii k_\perp/\rho_2)P'=0$, with $v_\perp'=(u_1-u_2)\,\ii k_\perp\zeta$ at the front. Let $k^2=k_x^2+k_\perp^2$ and $\cos\varphi=k_x/k$. The velocity along the wavevector, $(k_xv'+k_\perp v_\perp')/k$, then satisfies Eqs.~\eqref{eq:red3} and \eqref{eq:bcv} with $S\cos\varphi$ and $S_1\cos\varphi$ in place of $S$ and $S_1$, and takes the place of $v'$ in Eq.~\eqref{eq:red1}. Since $k_xS=kS\cos\varphi$ in $D$, these are the equations of a ripple of wavenumber $k$ along a shear $S\cos\varphi$, which gives Eq.~\eqref{eq:oblique}.

\emph{Numerical solution.} Equations~\eqref{eq:red1}--\eqref{eq:bcv} form a generalized eigenvalue problem for $\sigma$, in which $\zeta$ is an additional unknown. The half-line $y>0$ is truncated at a depth of 15 to $60\,u_2/S$, where the amplitude of the sound wave that travels toward the front is set to zero. Doubling this depth or increasing the number of Chebyshev collocation points by half changes $\sigma$ by less than $10^{-5}\,S$. Each ripple is followed by continuation from the limit $\chi\rightarrow\infty$, in which the root of Eq.~\eqref{eq:disp} is known. For oblique ripples, the problem with the two velocity components along the front, followed in $\varphi$ from $\varphi=0$, agrees with Eq.~\eqref{eq:oblique} to within $\TurnedErr\,S$ for $\chi=8$, 16.3 and 1000, $ku_2/S=0.3$ and 0.6, and $\varphi=30^\circ$ and $60^\circ$.

\subsection{Limit of high density ratio, with viscosity}

I now take the limit $\chi\rightarrow\infty$ at a fixed wavenumber $k\sim S/u_2$, and add a uniform kinematic viscosity $\nu_2$ behind the front, which leaves the steady flow unchanged. Equation~\eqref{eq:bcv} gives $v'\simeq\ii ku_1\zeta$, whereas $u'\sim\sigma\zeta$ and $P'\sim\rho_2u_2\sigma\zeta$: for $\sigma\sim S$, the ratios $u'/v'$ and $P'/(\rho_2u_2v')$ are of order $1/\chi$. If the term $D\,P'$ of Eq.~\eqref{eq:red1} is negligible (Sec.~\ref{sec:finite}), $\partial_yu'+\ii kv'=0$. The velocity then derives from a stream function $\psi=u'/(\ii k)$, and the Coriolis force is the gradient of $2\Omega\rho_2\psi$, which can be absorbed in the pressure without changing the conditions at the front, where $\psi$ vanishes with $u'$. The perturbations thus satisfy
\begin{gather}
\partial_yu'+\ii kv'=0,\label{eq:v1}\\
D\,u'+\tfrac1{\rho_2}\partial_yP'=\nu_2\nabla^2u',\label{eq:v2}\\
D\,v'-Su'+\tfrac{\ii k}{\rho_2}P'=\nu_2\nabla^2v',\label{eq:v2b}
\end{gather}
where $\nabla^2=\partial_y^2-k^2$. With viscosity, the conservation laws across the front involve the viscous stresses behind it, $2\rho_2\nu_2\,\partial_yu'$ normal to the front and $\rho_2\nu_2(\partial_yv'+\ii ku')$ along it. The jump of tangential velocity, multiplied by the mass flux $\rho_2u_2$, equals the stress along the front: at leading order, $v'-(\nu_2/u_2)\,\partial_yv'=\ii ku_1\zeta$, which only sets the amplitude of the ripple relative to $\zeta$. Since $u'/v'\sim1/\chi$, $u'=0$ at the front, and only the viscous stress remains in the pressure: with $\partial_yu'=-\ii kv'$,
\begin{equation}
u'=0,\qquad P'=-2\ii k\rho_2\nu_2\,v'\qquad\text{at }y=0.
\label{eq:v3}
\end{equation}
For $\nu_2=0$, Eqs.~\eqref{eq:v1}--\eqref{eq:v3} are the problem of Sec.~\ref{sec:limit}.

\subsection{Vorticity shed by the front and solution}

I multiply Eq.~\eqref{eq:v2} by $\ii k$ and subtract the $y$ derivative of Eq.~\eqref{eq:v2b}. The pressure disappears, and the derivative of $D$ yields a term $\ii kSv'$, which cancels $S\partial_yu'$. The vorticity $W'\equiv\ii ku'-\partial_yv'$ therefore obeys
\begin{equation}
\left(\sigma-\ii kSy+u_2\partial_y\right)W'=\nu_2\nabla^2W'.
\label{eq:v4}
\end{equation}
Since $u'_0=0$, $\partial_yv'_0=-W'_0$ and $\partial_y^2v'_0=k^2v'_0-\partial_yW'_0$. Inserting these expressions and the pressure of Eq.~\eqref{eq:v3} in Eq.~\eqref{eq:v2b} at $y=0$ gives the flux of vorticity that leaves the front, advective and diffusive,
\begin{equation}
u_2W'_0-\nu_2\,\partial_yW'_0=\left(\sigma+2\nu_2 k^2\right)v'_0.
\label{eq:v5}
\end{equation}
As in Sec.~\ref{sec:dispersion}, the wake must cancel the normal velocity caused by the deflection of the gas,
\begin{equation}
\int_0^\infty W'\,\ee^{-ky}\,\dd y=v'_0.
\label{eq:v6}
\end{equation}
This is the Laplace transform $\widehat W(q)\equiv\int_0^\infty W'\ee^{-qy}\,\dd y$ at $q=k$. Equation~\eqref{eq:v4} becomes
\begin{multline}
\ii kS\,\frac{\dd\widehat W}{\dd q}+\left[\sigma+u_2q-\nu_2\,(q^2-k^2)\right]\widehat W\\
=(u_2-\nu_2 q)\,W'_0-\nu_2\,\partial_yW'_0.
\label{eq:v7}
\end{multline}
I set $q=k-\ii kS\tau$ with $\tau\geq0$, so that $\ii kS\,\dd/\dd q=-\dd/\dd\tau$: $\tau$ is the age of the vorticity, and $kS\tau$ the wavenumber that it had across the wake when it was shed. The coefficient of $\widehat W$ in Eq.~\eqref{eq:v7}, integrated from 0 to $\tau$, is
\begin{equation}
\begin{split}
\Phi(\tau)={}&(\sigma+ku_2)\,\tau-\tfrac{\ii}{2}kS\,(u_2-2\nu_2 k)\,\tau^2\\
&+\tfrac13\nu_2 k^2S^2\tau^3.
\end{split}
\label{eq:Phi}
\end{equation}
The product $\widehat W\ee^{-\Phi}$ tends to zero for $\tau\rightarrow\infty$ (for $\nu_2=0$, provided that $\sigma_{\mathrm{r}}>-ku_2$). Integrating Eq.~\eqref{eq:v7} from 0 to infinity gives $\widehat W(k)$, which equals $v'_0$. With the flux of Eq.~\eqref{eq:v5},
\begin{equation}
\int_0^\infty\left[\sigma+2\nu_2 k^2-\nu_2 k\,(1-\ii S\tau)\frac{W'_0}{v'_0}\right]\ee^{-\Phi(\tau)}\,\dd\tau=1.
\label{eq:v8}
\end{equation}
For $\nu_2=0$, this is Eq.~\eqref{eq:disp}. The last term of the bracket is already proportional to $\nu_2$, so that $W'_0/v'_0$ can be replaced by its inviscid value $\sigma/u_2$. Since the integral of $\dd(\ee^{-\Phi})/\dd\tau$ equals $-1$, the inviscid dispersion relation implies $\int_0^\infty(1-\ii S\tau)\,\ee^{-\Phi}\,\dd\tau=0$ for $\nu_2=0$: this term is of second order in $\nu_2$, and neglecting it gives Eq.~\eqref{eq:viscdisp}. I also solve Eqs.~\eqref{eq:v1}--\eqref{eq:v3} directly, by Chebyshev collocation. Near the fastest ripple, the error of Eq.~\eqref{eq:viscdisp} in $\sigma$ decreases from $10^{-2}\,S$ at $\Rs=5$ to $5\times10^{-4}\,S$ at $\Rs=30$. The direct solution is used for $\Rs<20$ in Fig.~\ref{fig:viscous}(a).

\emph{Error function and limits.} For $\nu_2=0$, let $a=\sigma+ku_2$ and $b=kSu_2$. Completing the square in the exponent of Eq.~\eqref{eq:disp}, $-a\tau+\tfrac{\ii}{2}b\tau^2=z^2-(z+\ee^{-\ii\pi/4}\sqrt{b/2}\,\tau)^2$ with $z=\ee^{\ii\pi/4}a/\sqrt{2b}$, yields Eq.~\eqref{eq:erfc}. For long ripples, $a\simeq\sigma$ and the only remaining rate is $\sqrt b$, which gives Eq.~\eqref{eq:long}. For short ripples, $\sigma\simeq-ku_2+(\Clr+\Cli\,\ii)\sqrt b$, a limit approached slowly.

\section{\label{app:equations}Equations solved for bow shocks}

This appendix gives the equations behind the results of Sec.~\ref{sec:curved}: the computed flows and their linear problems, then the thin-layer model.

\subsection{Steady flow and linear problems}

Lengths are in units of the radius $R$ of the body and velocities in units of $U_\infty$. Polar coordinates $(r,\theta)$ are centered on the center of curvature of the nose. The shock is a fitted discontinuity at $r=1+d(\theta,t)$, and the shock layer is mapped onto a rectangle by $r=1+\eta\,d$, with $0\leq\eta\leq1$. The unknowns are $\rho$, the radial and polar velocities $(V_r,V_\theta)$ and $P$ at each node, and the distance $d$ of the front at each angle (Sec.~\ref{sec:whole}). They obey the Euler equations, planar for a cylinder and axisymmetric for a sphere; for a gas in chemical equilibrium, $c$ is the equilibrium sound speed. At $\eta=1$, the four conditions of Eq.~\eqref{eq:rankine} are imposed between the uniform stream and the gas of the layer, for a front of slope $g=\partial_\theta d/(1+d)$ that moves at $\partial_td$. A fifth equation closes the system for $d$: the combination of the interior equations carried by the sound wave that reaches the front from the layer. At $\eta=0$, the normal velocity vanishes and the entropy is that of the gas that crossed the shock on the axis; the two other equations are the tangential momentum equation and the combination carried by the sound wave that reaches the body. Both directions use Chebyshev collocation, with the parity of each field about the axis built into the derivative matrices. No condition is imposed at the last angle, $69^\circ$, where the flow is supersonic along the body. The steady equations are solved by Newton iterations, with the exact Jacobian of the discrete equations, and density ratios are reached by continuation in $\gamma$.

All the linear results use the same equations, discretized in the same way across the layer and linearized about the steady flow: $\mathsf A\,\bm X+\mathsf B\,\partial_t\bm X=\bm b$, where $\bm X$ gathers the perturbations of the unknowns, and $\bm b$ is the disturbance of the upstream state in the jump conditions. The displacement of the front normal to itself is $\zeta=d'/\sqrt{1+g^2}$.

\emph{Quasi-parallel modes.} At the angle $\theta$, the perturbations are sought as $\bm X(\eta)\exp(\sigma t+\ii k\theta)$, with $k$ per radian ($kR$ in Sec.~\ref{sec:whole}). The steady flow and all its derivatives, including those along $\theta$ and the curvature of the layer, are kept; only the derivative of the amplitude $\bm X$ along $\theta$ is dropped. The wavenumber is thus measured along the body; for the thin-layer model, whose wavenumber is measured along the front, it is divided by $1+d$. For oblique ripples, the perturbations also vary sinusoidally along the transverse direction, with the transverse velocity as a fifth unknown; on a sphere, the transverse wavenumber is treated as continuous. The displacement of the front is an unknown of the problem, as in Ref.~\onlinecite{Bethune2023}. A mode is retained when it is found, to within $3\times10^{-3}\max(1,|\sigma|)$, with two numbers of nodes across the layer. At a real frequency $\omega$, the same problem gives a complex wavenumber $k(\theta)$, which is followed along the front. The derivative of the amplitude along $\theta$ is restored at the next order, through a solvability condition with the adjoint problem, and the $N$ factor of the displacement is the integral of $-\mathrm{Im}\,k$ corrected in this way.

\emph{Response of the whole flow.} For an upstream disturbance at a real frequency $\omega$, $(\mathsf A-\ii\omega\mathsf B)\bm X=\bm b$ is solved over the whole layer, with up to 420 angles and finite differences of order 8 along $\theta$. In Sec.~\ref{sec:threshold}, the upstream density is disturbed between $26^\circ$ and $37^\circ$ by a sum of six sines that vanish at the ends of this interval, and the largest displacement of the front between $52^\circ$ and $66^\circ$ is retained for a disturbance of given norm. The flow amplifies the disturbance where this displacement, divided by the largest one in the first interval, exceeds \EvenRatio, the value of this ratio for a neutral wave, i.e., a wave that neither grows nor decays, fed by a disturbance that is uniform over the first interval. In Sec.~\ref{sec:gain} and in Fig.~\ref{fig:setup}(b), the disturbance of the upstream density has a Gaussian envelope, centered at $21^\circ$ (Fig.~\ref{fig:nfactor}) or $24^\circ$ (Fig.~\ref{fig:setup}) and negligible beyond $30^\circ$ or $40^\circ$. Its phase along $\theta$ is that of the wave followed at the same frequency.

\emph{Growth at a fixed position.} For the criterion of Briggs (Sec.~\ref{sec:gain}), the same problem is solved for the complex wavenumbers $k$ at a complex rate $\sigma_{\mathrm{r}}-\ii\omega$, for 13 real frequencies $\omega$ that span those of the unstable ripples. At a growth rate $\sigma_{\mathrm{r}}$ above that of every ripple, the waves found with two numbers of nodes (31 and 39) and $|k|<800$ per radian are sorted into those that decay downstream ($\mathrm{Im}\,k>0$), which travel downstream, and those that decay upstream. Each wave is then followed while $\sigma_{\mathrm{r}}$ is lowered to zero. Where two waves of opposite kinds come closer than 0.3 times $1+|k|$, the saddle point of $\sigma(k)$ nearby is located by Newton iterations on $\dd\sigma/\dd k=0$; its growth rate is that of the merging.

\emph{Conditions on the body.} The wall, $V_r'=0$, is replaced by $P'+\rho cV_r'=0$ for a body that absorbs the sound that reaches it along its normal, or by $P'=0$ for a body that holds the pressure fixed; the three other equations at the body are unchanged.

\emph{Front held in place.} To hold the front, the four jump conditions are replaced by $P'-c^2\rho'=0$, $V_\theta'+gV_r'=0$, $P'-\rho c\,(V_r'-gV_\theta')/\sqrt{1+g^2}=0$ and $d'=0$: the front sheds no entropy and no vorticity, and sends no sound into the layer, while the sound that reaches it leaves freely.

\subsection{\label{app:thin}Thin-layer model}

The thin-layer model replaces the computed flow with the thin layer behind a strong shock (negligible upstream pressure) of constant curvature $\kappa$ in a perfect gas, for which $\chi=(\gamma+1)/(\gamma-1)$ everywhere. Its only inputs are $\chi$, $\beta$, $\kappa$ and $j$: the flow is planar ($j=0$, $\kappa_\perp=0$) or axisymmetric ($j=1$, $\kappa_\perp=\kappa$).

\emph{Steady layer.} Where the shock angle is $\beta$, the gas at the depth $y$ crossed the front closer to the nose, where the shock angle was $\beta'\geq\beta$. It has kept its entropy and total enthalpy,
\begin{equation}
\frac{P}{\rho^\gamma}=\frac{(1-1/\chi)\,\rho_1U_\infty^2\sin^2\beta'}{(\chi\rho_1)^\gamma},\qquad V^2=U_\infty^2-\frac{2\gamma}{\gamma-1}\frac P\rho,
\end{equation}
where the normal velocity is neglected in the enthalpy. The pressure balances the centrifugal force of the gas that follows the front, and the depth follows from the conservation of mass:
\begin{equation}
\partial_yP=-\kappa\rho V^2,\qquad\rho V\,\dd y=\rho_1U_\infty\sin\beta'\left(\frac{\cos\beta'}{\cos\beta}\right)^{j}\frac{\dd\beta'}{\kappa}.
\end{equation}
These relations give $\rho$, $P$ and $V$ as functions of $y$ by quadrature, down to the gas that crossed the front where its normal made an angle of $1.7^\circ$ with the stream. The normal velocity is $u=V\,\partial y/\partial x$ for a given parcel, with $x$ the distance along the front, and $u=u_2$ at the front.

\emph{Linear waves.} In the frame that moves at $v_{\mathrm{t}}$ along the front, with $\tilde\rho\equiv\rho'/\rho$, $\tilde P\equiv P'/P$ and $D\equiv\sigma+\ii k\,[V/(1-\kappa y)-v_{\mathrm{t}}]+u\,\partial_y$, the waves $\exp(\sigma t+\ii kx)$ obey
\begin{align}
&D\tilde\rho+u'\,\partial_y\ln\rho+\partial_yu'+\ii kv'=0,\\
&D\tilde P+u'\,\partial_y\ln P+\gamma\left(\partial_yu'+\ii kv'\right)=0,\\
&Du'+u'\,\partial_yu+2\kappa Vv'+\frac P\rho\left[\partial_y\tilde P+(\tilde P-\tilde\rho)\,\partial_y\ln P\right]=0,\\
&Dv'+u'\left(\partial_yV-\kappa V\right)+v'\,\partial_xV+\ii k\,\frac P\rho\,\tilde P=0.
\end{align}
At the front, displaced by $\zeta$,
\begin{equation}
\begin{aligned}
\tilde\rho&=-\zeta\,\partial_y\ln\rho, & \tilde P&=-\frac{2\sigma\zeta}{u_1}-\zeta\,\partial_y\ln P,\\
u'&=\left(1-\tfrac1\chi\right)\sigma\zeta-\zeta\,\partial_yu, & v'&=\ii k\,(u_1-u_2)\,\zeta-\zeta\,\partial_yV,
\end{aligned}
\end{equation}
and the equation carried by the sound wave that reaches the front closes the system for $\zeta$. At the base of the layer, $u'=0$. With a uniform shear and without the other gradients, these equations are the sheared-front problem. Where the model is compared with the sheared front (Secs.~\ref{sec:loss} and \ref{sec:whole}), the scales of the latter use $S=W_2-\kappa v_{\mathrm{t}}$, i.e., Eq.~\eqref{eq:shear_curved} without the term $\partial_xu_2$, lower by a fraction $1/[(\chi-1)(\chi-2)]$, i.e., less than 1\% for $\chi\geq12$.

\section{\label{app:numerics}Numerical methods and checks}

All the calculations are steady or linear. Unless otherwise stated, the linear ones use Chebyshev collocation.

\emph{Bow shocks.} For the cylinder, the total enthalpy and the stagnation pressure match their exact values to better than $10^{-5}$. For spheres at $\chi_{\mathrm{n}}\geq9$, the standoff distance of the shock is \Stand{} times $R/\chi_{\mathrm{n}}$, as expected from published correlations.\cite{Hornung2019} For dissociating air and carbon dioxide, the composition at equilibrium is given by the partition functions of the species; the density ratio of a normal shock in air agrees to about 1\% with that obtained from published fits of the thermodynamic properties.\cite{DAngola2008} The response of the whole flow to an upstream disturbance recovers the exact response of a planar shock\cite{McKenzieWestphal1968} when the wavelength decreases, with an error of 5\% at $kR=100$ and 0.5\% at $kR=1000$. The same programs find the planar shock without shear to be stable, and recover the instability thresholds of Refs.~\onlinecite{SwanFowles1975,BatesMontgomery2000} for other equations of state.

\emph{Critical density ratio.} At each of eleven polar angles, from $11^\circ$ to $67^\circ$, the largest growth rate of the quasi-parallel modes is computed for ten values of $\gamma$ (\GasLoS{} to \GasHiS{} for spheres, \GasLoC{} to \GasHiC{} for cylinders), over wavenumbers from 12 to $108/R$ and with 27 and 35 nodes across the layer. The threshold $\chi_{\mathrm{c}}$ then follows from the two lowest density ratios at which this rate meets the two conditions of Sec.~\ref{sec:threshold}. No value is given where fewer than two density ratios do, which is the case at $11^\circ$. For the neutral curves of Fig.~\ref{fig:threshold}(a), the growth rate of each ripple is interpolated between \MapGases{} values of $\gamma$ at a fixed $k/\chi_{37}^2$, and the straight line that is extended to zero passes through the density ratios at which this rate equals $\FloorRate$ and $\FloorTop\,U_\infty/R$. The thresholds of Fig.~\ref{fig:viscous}(b) follow from the same rule, applied to the largest growth rate of six values of $\gamma$ at each Reynolds number: unlike the rule of the two lowest density ratios, it does not jump when viscosity changes which gases exceed $\FloorRate\,U_\infty/R$. For the sphere at $\Rb\geq10^4$, its lower level is read between a gas whose modes decay and the first gas whose modes grow. Both rules agree to within about \VruleHigh{} for $\Rb\geq10^3$.

\begin{table}
\caption{\label{tab:conv}Growth rate, in units of $U_\infty/R$, of four quasi-parallel modes at $\theta=37^\circ$ on spheres (Mach 10) against the number of nodes across the layer. First three lines: density ratio $\chi_{37}$ at this position, wavenumber, and ratio of the growth rate to the strain rate $a_{\mathrm{w}}$ of the steady flow at the wall. By default, results use 27 and 35 nodes.}
\begin{ruledtabular}
\begin{tabular}{ccccc}
\tabConv
\end{tabular}
\end{ruledtabular}
\end{table}

\emph{Convergence of the quasi-parallel modes.} Table~\ref{tab:conv} gives the growth rate of four ripples that grow faster than $a_{\mathrm{w}}$ against the number of nodes across the layer. Refining the steady flow from 25 by 12 to 39 by 20 nodes changes the third of these rates by at most $10^{-5}\,U_\infty/R$. From 27 nodes on, the ripples with $\sigma_{\mathrm{r}}>a_{\mathrm{w}}$ are known to within about $\ConvGrow\,U_\infty/R$, and to within \ConvShort{} for the short ripple at $\chi_{37}=23$. A marginal ripple ($\chi_{37}=\ConvChi$, $kR=\ConvK$), for which $\sigma_{\mathrm{r}}\approx\ConvRatio\,a_{\mathrm{w}}$, is not regular at the wall (Sec.~\ref{sec:threshold}): its computed rate varies by $\ConvDrift\,U_\infty/R$ between 27 and \ConvNodes{} nodes without settling. Below the threshold ($\chi_{37}=\DampChi$), the mode retained at $kR$ from 16 to 28 changes by up to $\DampScatter\,U_\infty/R$ with the pair of numbers of nodes (27 and 35, 45 and 57, 81 and 111). With viscosity (Sec.~\ref{sec:viscous}), the marginal ripple converges, to within $\VregHi\,U_\infty/R$ between 31 and 57 nodes for $\Rb=10^5$. Three calculations of $\chi_{\mathrm{c}}$ at $\theta=37^\circ$ [27 and 35 nodes with ten values of $\gamma$, Sec.~\ref{sec:threshold}; 45 and 57 nodes with \MapGases, Fig.~\ref{fig:threshold}(a); 31 and 39 nodes with six, the program of Sec.~\ref{sec:viscous} without viscosity; the last two by the rule of the neutral curves] give \ThreeS{} for the sphere and \ThreeC{} for the cylinder. Without viscosity, the two programs that compute the response of the whole flow agree to within \AgreeFlow{} on the density ratio beyond which it amplifies.

\emph{Viscous structure of the shock.} For the test of Sec.~\ref{sec:viscous}, the steady profile of the shock is that of Becker:\cite{Becker1922} for a Prandtl number of $3/4$, the total enthalpy is uniform and the velocity follows from a quadrature. A uniform force per unit mass along the front maintains the shear, $S/\chi$ ahead of the shock and $S$ behind it, and the heat released by this shear is removed. The linearized Navier--Stokes equations are discretized by seven-point finite differences, from the stream to $16\,u_2/S$ behind the shock, on a grid that follows the local thickness of the profile; increasing the number of nodes by half changes the growth rate by at most $\Sgrid\,S$. The same equations behind a discontinuity, with the viscous stress and the heat flux in the jump conditions, give the growth rate of the discontinuous front.

\emph{Disturbances of published cases.} For Sec.~\ref{sec:lab}, the stream carries a disturbance of the transverse velocity, $\varepsilon A\sin(2\pi U_\infty t/\lambda)$ in units of $U_\infty$, with the profile $A$ across the stream of \citet{Lemieux1999} and wavelengths $\lambda$ from 0.25 to $4\,R$. The response of the whole flow at the frequency $2\pi U_\infty/\lambda$ gives the displacement of the front per unit amplitude $\varepsilon$; the weak sound that the disturbance emits on its way to the shock is left out.

\emph{Relaxation of air.} For Sec.~\ref{sec:entry}, the relaxation length of air behind the front is estimated at an altitude of 50~km, for the normal velocity at $\theta=37^\circ$ on a sphere: the composition is integrated in time behind a normal shock with the rates of Ref.~\onlinecite{Park1993} at one temperature, without ions, from the state without dissociation (vibrations in equilibrium). The length retained is that over which 90\% of the rise of the density ratio has occurred. This is an order-of-magnitude estimate.

\emph{Rotating flows.} The isothermal flow across a tightly wound arm depends only on the coordinate across the arm; I use the potential, rotation and sound speed of Kim, Kim, and Kim.\cite{Kim2014} Behind the shock, the gas accelerates through a sonic point, beyond which nothing returns to the front; the modes are computed between the shock and this point, and no perturbation enters ahead of the shock.

\bibliography{curved_shocks}

\end{document}